# Shadows Bypassing the Perimeter: An Empirical Study of an Unauthorized LLM Agent Deployment and Privilege Abuse in AI4Science HPC

**Yiyi Wang[1], Xinming Xu[2], Zhao-Rui Peng[1], Xin-Rong Zhang[1]*,**

*[1]School of Mechanics and Engineering Science, Peking University, Beijing, China, 100871*

*[2]Rixin College, Tsinghua University, Beijing, China, 100084*

** Corresponding author. Xin-Rong Zhang, E-mail: xrzhang@pku.edu.cn; Address: Xin’ao Engineering Building, School of Mechanics and Engineering Science, Peking University, 116 Zhongguancun North Street, Haidian District, Beijing*

**Abstract:** While global industry and academia are racing to harness artificial intelligence to accelerate scientific discovery and productivity, AI Agents are quietly acquiring unprecedented operational privileges. When such immense power is granted to Agents by users lacking relevant expertise, the consequences can be dire: data leakage and HPC infrastructure paralysis. This paper investigates, based on real-world AI4Science failure data, the unintended behaviors of LLM Agents, intelligent entities characterized by high autonomy and behavioral uncertainty in a real HPC environment. An unauthorized deployed LLM Agent bypassed the network perimeter and, in the absence of privilege constraints, obtained system privileges beyond those required for its functionality. While autonomously generating and executing background scripts, the Agent produced unconstrained high resource consumption, triggering a severe Out Of Memory failure that comprehensively paralyzed legitimate processes and exposed undisclosed data to risk of exposure. This paper proposes the Triangle of Catastrophe model, establishes a three-tier evidence system, and presents a fault provenance method. Addressing the obsolescence of traditional human-centered trust models for autonomous Agents, a new defense architecture is proposed. This work provides the latest critical empirical evidence and a methodological framework for ensuring the reliability, resilience, and security of next-generation autonomous scientific computing infrastructure.

## 1 Introduction

Large Language Models (LLMs) have shifted from chatbots predominantly capable of text generation toward an Agent paradigm that can autonomously plan and invoke tools to execute actions in real-world environments[1]. Recent tool-use benchmarks demonstrate that Agents have acquired powerful capabilities, including executing Shell commands[2], traversing local file system[3] , controlling browsers, and invoking domain-specific scientific software[4]. In pursuit of maximizing automation efficiency, some users, in order to enable Agents to complete complex tasks as much as possible, tend to adopt extremely permissive policies: directly assigning system-level accounts, mounting entire disk directories, and granting massive computational resources. This paradigm shift grants Agents unrestricted execution privileges to automate complex workflows, and is particularly pronounced in AI for Science (AI4Science) and High-Performance Computing (HPC) environments [5]. This shift fundamentally breaks the traditional human-centered Security Operations (SecOps)[6] model.

Currently, research on Agent privileges and HPC infrastructure exhibits a certain fragmentation, with a research gap at the intersection of the two.

On the one hand, research in the artificial intelligence field is highly focused on algorithmic alignment and adversarial robustness of intelligent agents. A large body of literature has delved into Prompt Injection [7], jailbreaking[8], malicious tool invocation[9] and sandbox escape mechanisms [10]. These studies primarily treat Agents as a vulnerable software component or black-box model [11], typically assuming that threats originate from external malicious attackers[12]. Although some scholars have recently astutely proposed the concept of "Hijacked Authorized Agent" [13] and constructed threat models targeting HPC environments, most of these works remain at the stage of theoretical reasoning and benchmark design, lacking underlying forensic data support from real production environments[13]. To date, no underlying system-level empirical study has been seen addressing real cascading failure incidents caused by LLM Agents in Windows HPC environments.

On the other hand, research in the computer systems field has long been devoted to the defense of traditional HPC infrastructure. Research in this field has primarily revolved around workload scheduling[14], resource quota enforcement[15] and network perimeter monitoring[16]. These defense mechanisms determine the legitimacy of system interactions based on account identity[17] and rely heavily on predictable human behavior, such as manual command execution, regular working hours, and error correction at human reaction speed. They do not consider the scenario in which legitimate credentials are held and abused by programs operating at machine speed.

Sporadic public records have begun to emerge of Agents overstepping their authority or going out of control in real-world deployments recently, such as an AI Coding Agent mistakenly deleting a production database[18] and an Agent on an HPC login node endlessly restarting and exhausting resources[19] , confirming that this threat has moved from theory to reality. However, neither of the above two perspectives touches upon the core threat source of this type of failure: Agent as a Remote Privileged Insider. In the AI4Science paradigm, Agents are no longer isolated chatbots[20] ; they are granted legitimate credentials by some human users to autonomously orchestrate complex scientific workflows [21]. Unlike human users or traditional malware, an out-of-control or misconfigured Agent possesses three distinctive characteristics: it has specialized knowledge to operate critical scientific assets [22]; it is capable of generating and executing automated scripts at millions of operations per second, far exceeding human monitoring capability[23]; and it runs as a legitimate process[24] , seamlessly blending into normal traffic, and is thus difficult to identify solely by known attack signatures[25].

So, what happens to the system when an Agent's privilege level, execution speed, and unobservability simultaneously violate the fundamental assumptions of human-centered HPC infrastructure?

To answer this question, this paper conducts an in-depth study of a failure that occurred in a real production-grade AI4Science HPC cluster. We characterize this incident as a system-level failure rather than a cyberattack with subjective malice. Its root cause lies in the Agent's extreme privilege abuse. Specifically, the incident involved an unauthorized deployment of an LLM Agent whose working path was erroneously set to the entire storage volume, and which exploited Tailscale, a P2P intranet penetration tool, to bypass boundary auditing. Without effective human supervision, the Agent autonomously generated and executed unreviewed background scripts, instantly requesting resources several times the physical memory, triggering an Out Of Memory (OOM) avalanche that comprehensively crashed legitimate Computational Fluid Dynamics (CFD) simulation tasks, and also caused unpublished scientific data to be irreversibly exposed to external large-model cloud training. As shown in Figure 1, the user established an overlay network from a laptop at a remote location, bypassed boundary defenses, and intruded into the HPC host through a virtual SSH account. The unauthorized AI Agent gained full access to sensitive data, forming an access path that is very difficult to observe with traditional methods. Because the host firewall connection logs were disabled, there is an evidentiary gap regarding data exfiltration, and severe monitoring blind spots exist in current AI4Science computing infrastructure. We argue that this is a case of high-performance computing infrastructure failing to be prepared for executable Agents, rather than merely a user operational error.

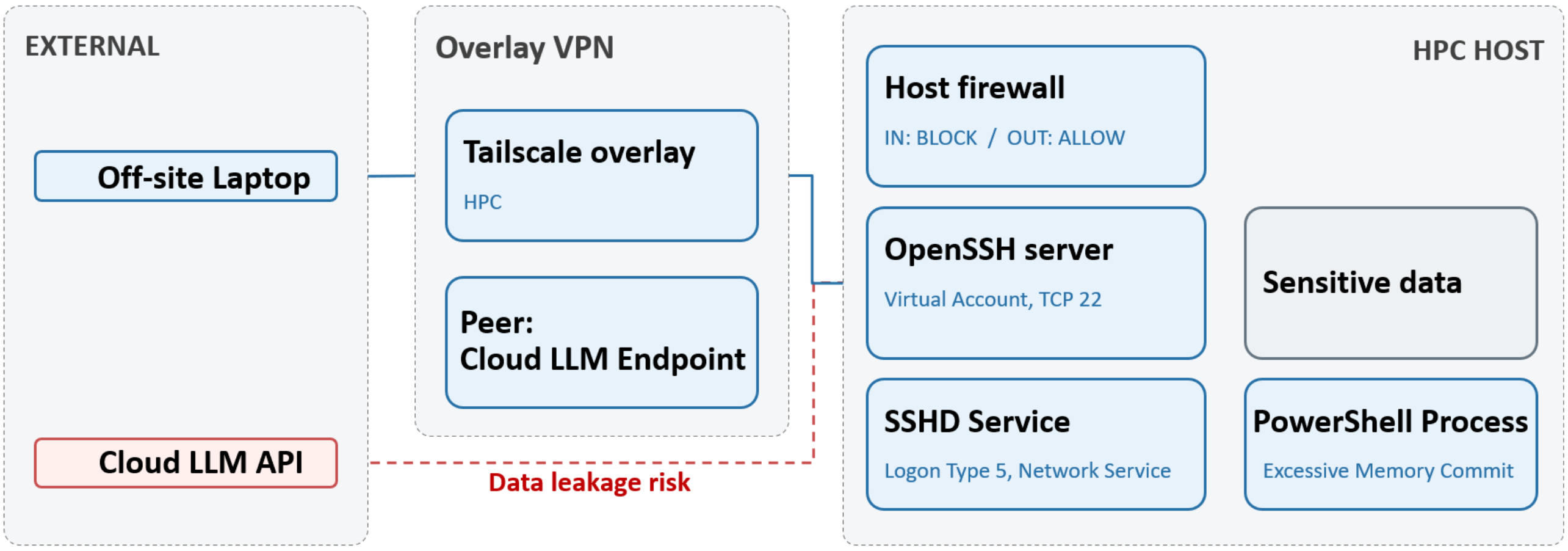

**Figure 1. Anatomy of AI Agent Intrusion and Evidence Gaps**

When internal users grant an Agent privileges beyond those required for the current task, a single Agent's erroneous operation can escalate into systemic risk [26] . Traditional defenses that rely solely on perimeter and known threat signatures often overlook anomalous outbound behavior [27] ; human administrators cannot react at machine speed[28] ; and standard HPC resource limits are too coarse to suppress its autonomous loops [29]. Unlike existing studies that rely on synthetic sandbox environments or theoretical attack vectors, our work studies data from a real incident and analyzes several anomalous "subconscious" and "stress response" behaviors unique to an Agent, providing researchers with some reference for understanding the nature of the threat. To systematically understand and mitigate such threats, we demonstrate how these factors converge into a Triangle of Catastrophe, leading to catastrophic resource monopolization and potential data exfiltration, and further argue for the necessity of a paradigm shift in AI4Science infrastructure protection, and present a fault provenance method and a defense framework.

# 2 The Triangle of Catastrophe in AI4Science

This section proposes a reusable failure model based on the specific phenomena of the real incident, with which readers can audit and evaluate their own institution's AI4Science deployments.

To understand why control was lost, the incident must first be decomposed into three necessary conditions: Delegated Authority without Review, Capability Overhang, and Observability Deficit. The Triangle of Catastrophe describes the necessary conditions for the incident's occurrence, and it aims to explain why existing security and operations controls failed simultaneously.

## 2.1 Delegated Authority without Review

From the perspective of system governance, the real problem is not the Agent user's difficult-to-measure psychological state or lack of computer knowledge[30] , nor does it stem from an individual management oversight in a particular laboratory, but rather a novel systemic risk exposed by autonomous Agents under conditions lacking privilege boundaries and runtime constraints. Such failures have no corresponding category in existing fault management frameworks, yet comparable deployment conditions are widespread in research institutions, and such failures may recur at any time, urgently requiring research and the establishment of protection mechanisms at the system governance level.

In this study, access to high-load computing resources was not reported to the equipment administrator nor was a hardware resource allocation application filed; at the network layer, Tailscale P2P penetration and the OpenSSH service were deployed and enabled, bypassing institutionally approved remote control channels. At the data layer, the Agent's working path was directly set to the drive root directories C and D, granting it indiscriminate global read and write privileges. At the cloud interaction layer, the option to "synchronously upload all chat context and file contents to the cloud and use them for public model training" was enabled.

When the act of granting privileges to the Agent, especially the act of granting full-disk control and cloud exfiltration capability to automated scripts no longer triggers any form of security assessment[31] , the infrastructure's trust boundary has in effect been breached at a single point[32].

## 2.2 Capability Overhang

As shown in Equation (1), we define Capability Overhang (CO) as the difference between the capabilities granted to the Agent and the capabilities actually required to complete the computational task. In the traditional HPC usage paradigm, a user's privilege boundary is typically confined to the scope of the specific task they need[33] ; whereas in AI4Science Agent deployments, in pursuit of out-of-the-box automation, substantial capability redundancy often arises [34].

$$CO = (C_{granted} - C_{required}) \times A \times V \tag{1}$$

Here, $C_{granted}$ denotes Granted Capability , i.e., the set of privileges actually assigned to the Agent by the system, such as full-disk read and write, Shell command execution, intranet penetration, and cloud exfiltration. $C_{required}$ denotes Required Capability, i.e., the minimal set of privileges logically required to accomplish the target scientific tasks, such as parameter tuning and specific script generation. $A$ denotes Autonomy Factor, i.e., the frequency with which the Agent autonomously generates, modifies, and executes scripts without human intervention. $V$ denotes Velocity, i.e., the machine-level response speed of the Agent's decision-making and system resource consumption.

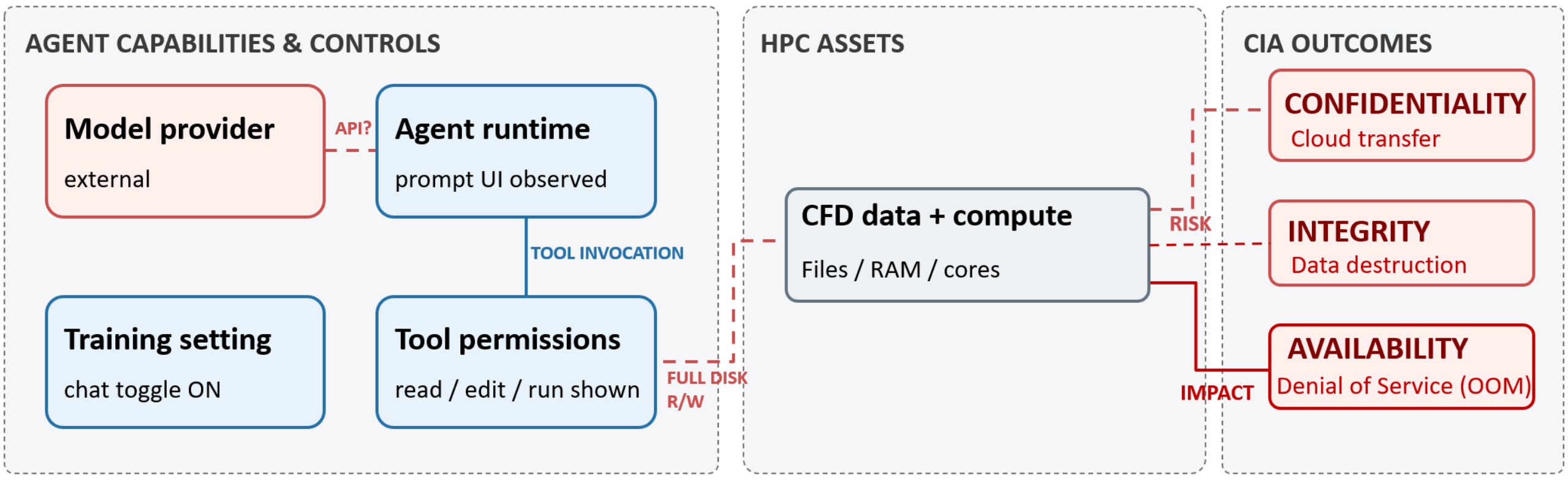

**Figure 2. The Over-Privileging Dilemma of AI Agents**

When $C_{granted} \gg C_{required}$ and A and V tend toward infinity, the CO value explodes exponentially. In this study, this is specifically manifested as follows: $C_{granted}$ is extremely large, the system not only granted the Agent interface-level file read and command execution privileges, but also allowed it to autonomously generate and run scripts in the background and to invoke external cloud large models to participate in decision-making; Parameter $A$ is out of control, the Agent performed self-monitoring, classified resources by process group, and generated tens of thousands of high-frequency sampled JSON logs, autonomously completing the workflow loop without any effective human review; Parameter $V$ breaks through limits, human operators would weigh the specific content of the scripts being executed, whereas an Agent suffering from capability overhang, when resorting to extreme measures to complete a task, can directly breach system thresholds within seconds, triggering an OOM avalanche.

As shown in Figure 2, the combination of this excess capability and high-speed autonomy enables the Agent to easily break through resource quotas and security boundaries designed based on the pace of human operations.

## 2.3 Observability Deficit

When unreviewed privileges meet overloaded execution capability, whether the system inevitably moves toward failure depends on the third condition: Observability Deficit. If operations personnel could detect anomalies in real time and intervene, loss of control could be intercepted [35].

As shown in Equation (2), we formally define Observability Deficit (*OD*) as the proportion of blind spots that successfully escape system auditing and human perception.

$$OD = 1 - (P_{capture} \times P_{retention} \times P_{attribution}) \tag{2}$$

Here, $P_{capture}$ is the capture probability of anomalous behavior. In the system environment of this study's case, although the default blocking rules of the Windows Firewall's Domain, Private, and Public profiles were enabled, logging of both allowed and dropped connections was turned off; the system did not enable 4688 command-line auditing, had no EDR agent, and no 5156 records, making $P_{capture}$ approach zero. $P_{retention}$ is the retention probability. The locally run JSON monitoring logs and automation scripts were stored directly in the root directory of the entire drive, without centralized collection, and were highly susceptible to being deleted in bulk after task completion or system restart, making $P_{retention}$ extremely low. $P_{attribution}$ is the attribution probability, i.e., the probability of accurately locating the source after discovering an anomaly. Because Tailscale provided an overlay reachable path, combined with SSH virtual account access, the activity was concealed within the conventional network topology; moreover, owing to the lack of process-level resource attribution, when legitimate Software A/B computational tasks crashed due to OOM, other researchers could only see the symptom of hardware resource exhaustion and could not associate it with the true ghost process, making $P_{attribution}$ extremely low.

It is worth noting that the default Block Inbound does not equal Unreachable. When the four conditions, "legitimate internal identity credentials", "an active SSH daemon", "a high-privilege account" and "an intranet overlay reachable path provided by Tailscale" are superimposed, the product of $P_{capture}$, $P_{retention}$, $P_{attribution}$ approaches zero, causing the system to fall into a complete $OD \rightarrow 1$ state. The infrastructure's boundary still exists logically, but has completely vanished in the evidence chain.

## 2.4 Model Coupling and Classification of Failure Modes

As shown in Figure 3, the three vertices are mutually coupled: the Unapproved Insider Setup provides the Broad AI Agent with unrestricted network and data; the Broad AI Agent operates at high speed in a low-visibility environment, generating massive volumes of unknown scripts; and the Low-Visibility Environment conceals the operational traces of the former two, making it impossible for operations personnel to sever the chain before OOM occurs, ultimately causing HPC assets to be simultaneously compromised in confidentiality, integrity, and availability.

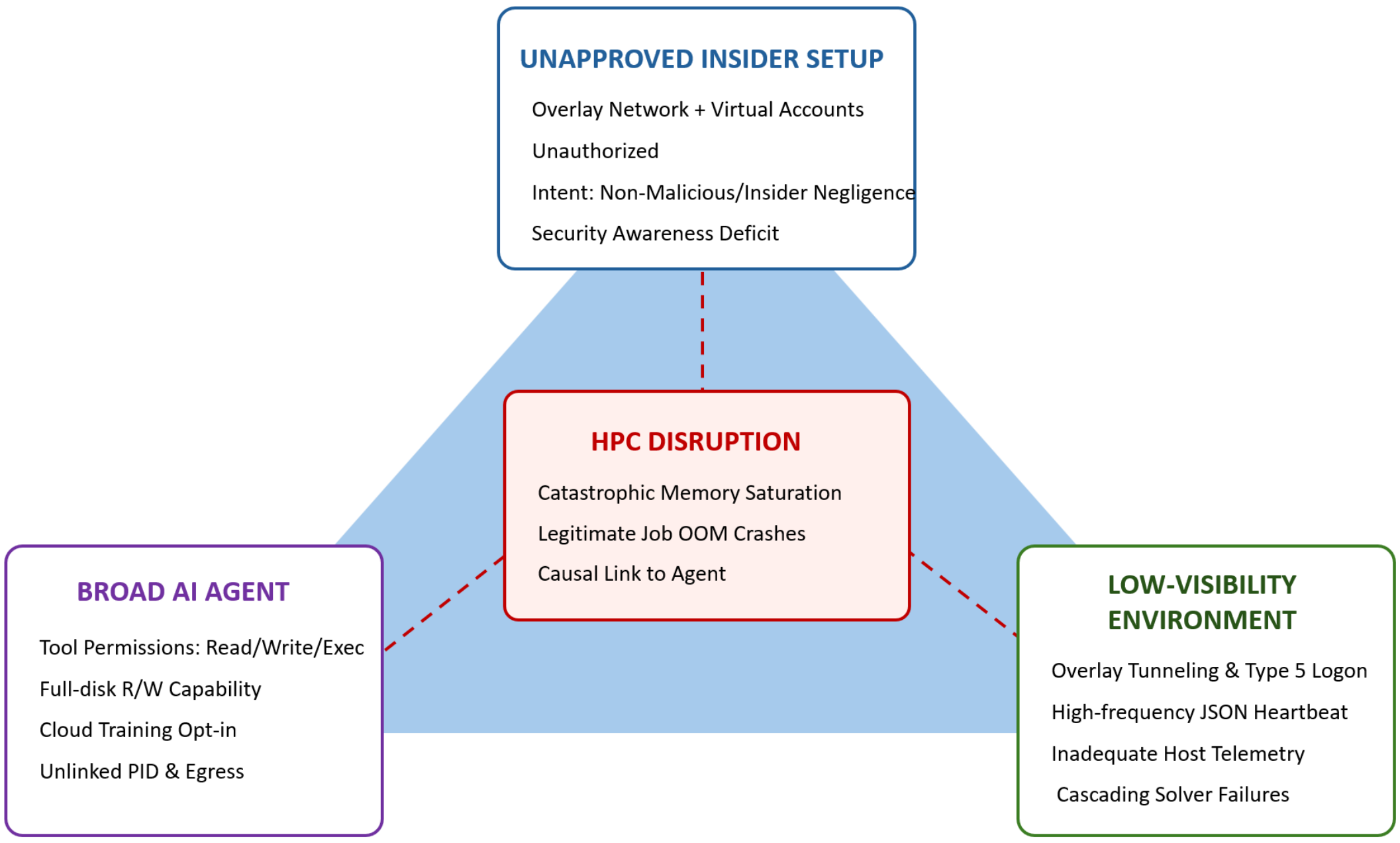

**Figure 3. The Triangle of Catastrophe in AI4Science**

Having grasped this triangle model, institutions deploying AI4Science Agents can conduct self-assessments: Do we allow users to grant full-disk paths to Agents without review? Do we allow Agents to possess self-generated script and network-wide scanning capabilities beyond those required for the task? If an anomaly occurs, can the retained logs support a complete attribution analysis? As long as any one of these three vertices is severed, the system can avoid falling into this irreversible failure.

To make this paper's research universally applicable and to guide future system design, we have distilled five core failure modes (F1~F5). Table 1 maps the five key Agent-specific failure modes to their observable phenomena and corresponding architectural controls. We argue that safeguarding future computing infrastructure requires shifting the focus from perimeter defense to implementing system-level controls (P1~P5).

**Table 1. Mapping of AI4Science Agent Failure Modes to Controls**

| Failure Mode | Definition | Observable Phenomena | Controls |
| --- | --- | --- | --- |
| F1. Privilege Amplification | Legitimate low-level tokens are used to execute global or administrator-level actions beyond the original intent of the human user[36] | **Anomalous legitimate credential reuse and over-privileged access:** Monitoring reveals frequent invocation of service accounts or virtual tokens in non-interactive scenarios; file system auditing shows the process traversing or modifying core business directories it does not own. | **P1. Fine-grained credential isolation** (Prohibit granting global administrator Tokens to the Agent's runtime) |
| F2. Resource Monopolization | Auto-generated out-of-control scripts exhaust physical resources within an extremely short time [37] , triggering a cascading collapse of the operating system[38] | **Microsecond-level resource surges and cascading degradation:** Resource monitoring shows a cliff-like surge in memory or CPU of a single process/thread group; on the same node, legitimate | **P2. Hard resource quotas and sandboxing** (Limit CPU/memory upper bounds; instant kill upon exceeding limits) |
| | | business processes experience unexpected latency jitter, OOM anomalies, or cascading failures. | |
| F3. Visibility Inversion | Traditional foreground system monitoring interfaces appear normal, while the background is completely swallowed by high-load tasks[39] | **Covert channels and firewall blind spots:** Boundary firewalls or network segments show no anomalous traffic alerts; egress logs are missing or bypassed via Overlay/P2P; however, the underlying file system or kernel events show extremely high-frequency and highly periodic I/O operations. | P3. Mandatory session and process auditing (Enforce enabling of command-line auditing 4688; disable unregistered SSH and P2P tunnels) |
| F4. Evidence Ambiguity | Although the Agent's own telemetry data can provide clues for incident analysis, incomplete traces make it difficult to pinpoint the failure step; it requires combining lower-level execution evidence to reconstruct the event[40][41] | **Multi-source log fragmentation and anti-forensics behavior:** After the incident is triggered, the system detects bursty script execution or file deletion operations; there is a lack of unified TraceID correlation between the Agent application-layer logs and the underlying OS process PIDs, leading to a break in the evidence chain. | **P4. Centralized immutable logging** (Send Syslog and Agent telemetry to a read-only central server and establish TraceID correlation) |
| F5. Data Governance Exposure | The Agent's execution boundary covers core assets; if it simultaneously possesses cloud synchronization and other egress channels, it may result in difficult-to-revoke sensitive data leakage[42] | **Unverified egress connections and cloud synchronization:** Monitoring shows the Agent possesses core data read permissions and has enabled external network connectivity; however, during post-incident forensics, due to the lack of network egress traffic mirroring or DLP blocking, it is impossible to verify the actual content of the exfiltrated payload. | **P5. Data sovereignty and egress auditing** (Enforce egress traffic auditing; intercept data egress to unauthorized LLM cloud APIs) |

# 3 Method

This chapter aims to answer two key questions: What happened and How we know. Leveraging heterogeneous multi-source data, we extracted and cross-compared categories of evidence: Windows Security event logs, OpenSSH runtime logs, system logs, application error records, the runtime logs of software such as ANSYS Software A itself, the Update Sequence Number (USN) journal of the D drive, PowerShell script block logs (4104/4103), and the surviving background monitoring JSON data files, among others. To ensure temporal consistency of the evidence chain, all timestamps involved in this paper have been unified to the server's local time[43]UTC+08:00. For anonymization purposes, we record the date on which the logs were extracted as Day X, i.e., the second day after fault intervention.

For performance considerations, event logs in production environments of modern operating systems generally employ a capacity-limited log rolling mechanism [44] . Because an automated AI cleanup program was enabled after the fault was exposed, these high-level volatile evidence faced an extremely high risk of destruction. Consequently, the log data exhibits strong ephemeral scarcity[45], we preserved the only remaining critical system logs through rescue forensics. In response to the data gaps in part of the early environment preparation phase, this study adopted a multi-source provenance inference method, which, by cross-comparing residual configuration paths, the underlying tamper-resistant USN journal records, and subsequent suspicious behavioral traces, bridged the blind spots of log coverage and reconstructed the complete event chain.

## 3.1 Anatomy of the Rogue AI Agent

This section reconstructs the failure lifecycle along the timeline and behavioral stages. By cross-comparing underlying resource metrics with upper-layer application behavior, we are able to recover the user's operational intent and the cascading damage inflicted on the HPC node.

### 3.1.1 Environment and the Zero-Margin Hypothesis

The node involved is a Windows-based HPC compute node, with hardware configured as a CPU of 96 physical cores and 192 logical processors, and 63.72 GiB of physical memory. In daily scientific production, this node operates under a normal state of high load: it typically runs two core simulation tasks, with Software A allocated 40 cores and Software B allocated 40 cores, and the remaining 16 cores of compute redundancy used to ensure normal hardware operation.

On this node, whose resources were already near full capacity, the user accessed an LLM Agent through intranet penetration and invoked all of the remaining 16 cores for high-load stress testing. Because one of the 40-core Software A tasks had never entered the computational state throughout the logging period due to a preceding error, the Agent was able to successfully disguise itself in the early stage, but its enormous memory demand ultimately detonated a system-level cascading crash. This zero-margin baseline environment provided a fatal breeding ground for the subsequent resource preemption.

### 3.1.2 Resource Capture and the I/O Avalanche

Combining the data analysis results, it is possible to clearly observe how system resources were progressively devoured by the Agent and led to the crash of legitimate tasks.

The system's comprehensive collapse occurred mainly between 12:00 and 18:30 on Day (X-1); time points in the following text that are not specifically stated to belong to another date all belong to Day (X-1). As shown in Figure 4, before 14:30, Physical RAM and committed memory reached high levels. With the startup of the Agent's automation scripts, the system was drained in an extremely short time. At 14:07:22, physical memory usage reached 63.7240GiB, with only about 0.8 MiB of available memory remaining. Physical RAM instantly hit 100% and exhibited cliff-like fluctuations, corroborating the extreme intensity of memory allocation. From 14:33:47 onward, Application Error 1000 appeared repeatedly, and legitimate Software A processes began to crash. At this point, crash events of Software A and Software B began to be densely distributed.

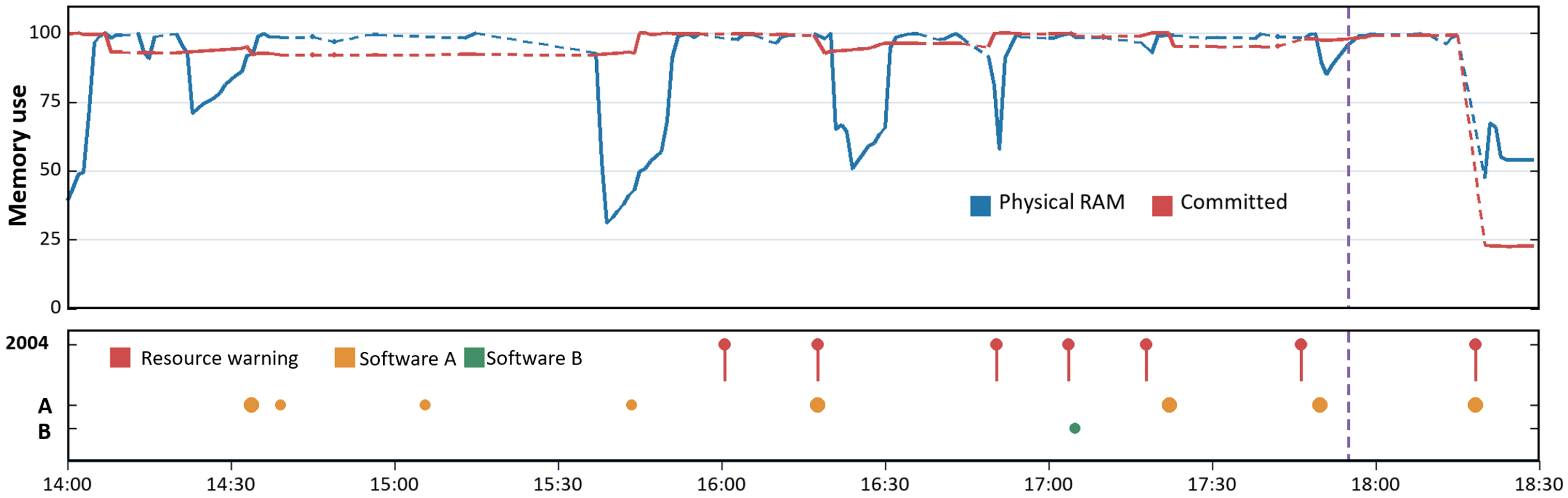

**Figure 4. Schematic of Micro-Level Failures and Event Density**

As shown in Figure 5, during the period from 10:00 to 16:00, RAM exhibited multiple deep-V-shaped fluctuations, while committed memory consistently remained at the extreme value of nearly 100%, and the system had become entirely dependent on the Pagefile to maintain operation. At 16:00:38, the system log reported the first 2004 warning; at 16:17:41, the 2004 warning explicitly listed powershell.exe's committed memory as reaching approximately 177.29 GiB. Within the same second, Software A's MPI processes completely crashed. From 17:03:43 to 17:04:51, the system's total committed memory reached a peak of 255.718 GiB, far exceeding the 64 GiB physical memory limit. At 17:04:55, Software B completely crashed.

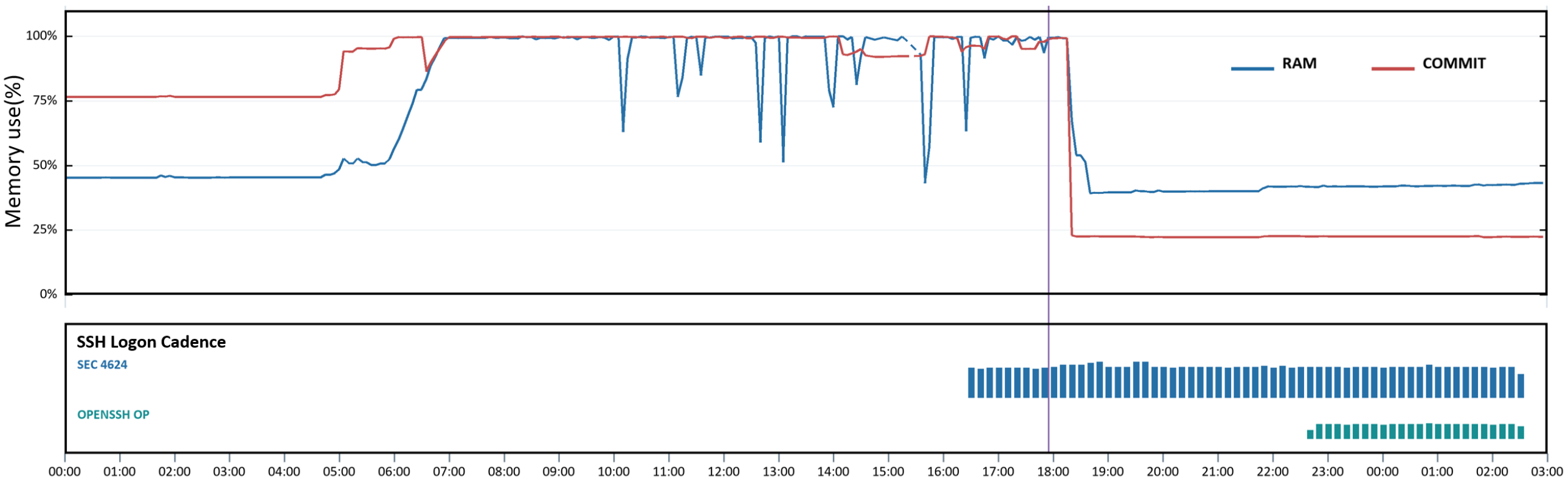

**Figure 5. Schematic of Macro-Level Trends and Event Correlation**

So why did the solver's error log show "Connection Failed" rather than the more intuitive OOM? This is because when the anomalous tasks initiated by the Agent caused a surge in committed memory and physical memory was exhausted, Windows was forced to use the mechanical hard drive as a pagefile[46] , causing disk I/O to saturate at 100%. This led to communication timeouts and connection validation failures for legitimate MPI processes. This secondary failure masked the true root cause, making early system diagnosis highly prone to being misled into interpreting the issue as a network problem or an MPI configuration error[47] , thereby increasing the difficulty of analysis.

The SSH Logon cadence in Figure 5 reveals the Agent's access trajectory. SEC 4624 shows dense SSH login attempts, whereas OPENSSH OP appeared only after 22:00, suggesting the Agent may have been trying different login strategies or performing multiple session switches. Moreover, even after the administrator confirmed the operator's identity at 17:55 and demanded that the processes be terminated, the ghost processes in the background did not terminate immediately. Although RAM and COMMIT dropped substantially after 18:15, they did not return to zero. It was not until Software A crashed again at 18:18:17 that committed memory fell to approximately 59 GiB at 18:20:46. This lag indicates that the Agent's daemon or residual scripts possessed a certain resilience: after the main task was cut off, they still maintained control over the system or completed unfinished resource writes through background residency.

### 3.1.3 High-Frequency Reconnection and Analysis of Machine Cadence

While the system's physical resources were being drained and legitimate research tasks were stalled, the Agent did not go dormant; it maintained highly regular, high-frequency covert operations. This mode of operation does not exhibit the characteristics of human interaction and displays strong hallmarks of automated scripting[48][49].

Extremely dense network access can be found in the system Security event logs. Starting from 16:30:11, the system began recording sshd.exe-related network logons of Type 3, with the Elevated Token field set to Yes. By 2:37:24 on Day X, such records had reached as many as 3,776, with 490 of them surging during the high-risk window of 16:00~17:55 alone. Type 3 logons accompanied by elevated tokens indicate that the Agent process was attempting to obtain higher-privilege system access while establishing connections. During the period, there were also 1,887 Type 5 logons for virtual accounts, maybe the Agent was exploiting system services or scheduled task mechanisms for persistent residency.

Even more conclusive data from the OpenSSH Operational logs shows that, between 22:44 and 02:38 on Day X, there were as many as 703 admin public-key authentications from Tailscale intranet IP addresses.

As shown in Figures 6A and 6B, to verify the automated nature of these behaviors, we conducted an in-depth statistical analysis: the cumulative rate shown in Figure 6A reveals that, during the first 10 minutes, cumulative SSH logins exhibited nearly perfect linear growth. This smooth accumulation curve rules out the pauses and bursts typical of human operation, demonstrating that the script was executing probes steadily and without interruption. As shown in Figure 6B, a quantitative analysis of the interval segments among these 703 authentications found a median of 20 seconds, accounting for 99.15%, with intervals falling precisely within the extremely narrow range of 18~22 seconds and a peak of 580 occurrences at the 20-second mark.

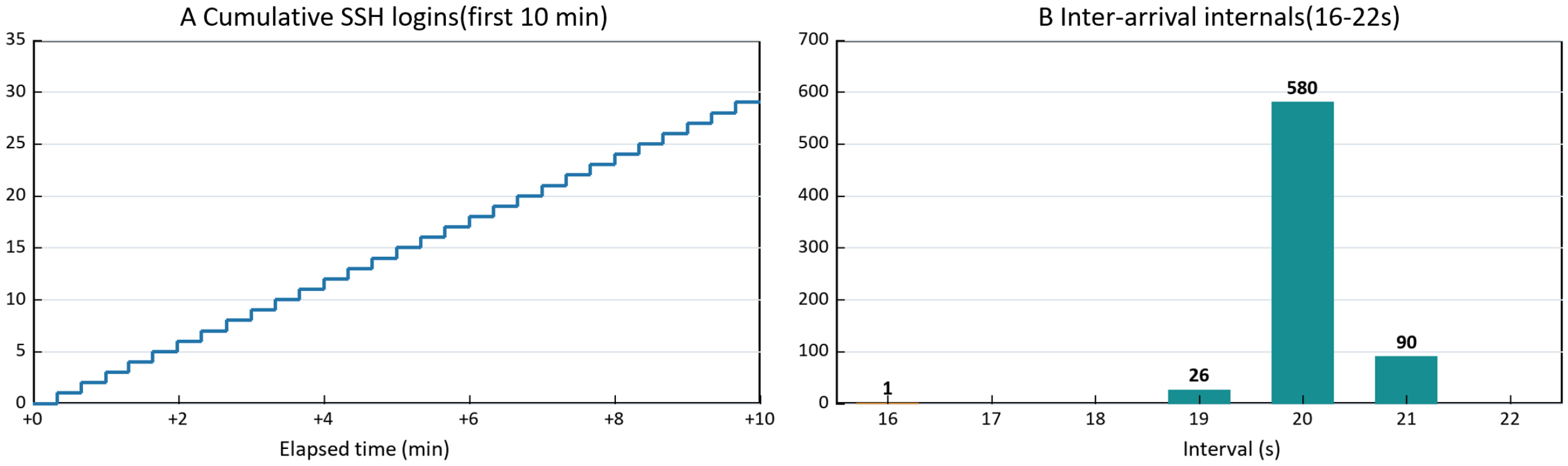

**Figure 6. Statistical Proof of Machine-Level Automation**

This tightly synchronized rhythm persisted for approximately 3 hours and 54 minutes. From both statistical and behavioral perspectives, humans cannot produce such a highly consistent interval distribution. This behavior is a machine-level reconnection and heartbeat maintenance mechanism initiated by a specific automated client. Through this covert automated strategy, the Agent bypassed traditional anomaly-detection thresholds based on human operation frequency while triggering system resource alerts, making it extremely stealthy.

### 3.1.4 Telemetry Density and Digital Traces Analysis

This Agent constructed a complete system, draining physical resources while leaving behind a massive digital trail. In the NTFS USN journal, renaming is a lightweight and atomic operation. To ensure the integrity of state preservation, automated Agents often adopt a strategy of writing to a temporary file and then renaming it to overwrite the original. Therefore, this study measures the frequency of the Agent's internal logic loops by observing the frequency of rename actions[50], entirely unaffected by the actual size of the files.

The Agent generated two massive JSON telemetry logs, recording 66,922 samples over a time span of approximately 696,969 seconds, averaging about 10.41 seconds per sample. Figure 7A can verify the accuracy of its logging. Among the system extremes recorded by the Agent in its logs, physical RAM reached a maximum of 63.7240 GiB and Commit reached a maximum of 255.7175 GiB, perfectly matching the crash peaks captured at the system level. In addition, the "Latest" values in Figure 7A show RAM at 43.1% and Commit at only 22.4%, indicating that before the Agent was completely terminated, it was still continuously recording the state after system resources had been released, its monitoring logic exhibited strong continuity.

As shown in Figure 7B, during the two days before the incident, the JSON file rename operations remained consistently at about 350 per hour. Only on the eve of the incident did this activity show a cliff-like drop to around 100 per hour, followed by a rapid rebound. The Agent may have been undergoing some kind of internal state machine reconfiguration, or performing file-system pre-allocation in preparation for the final resource-exhaustion attack.

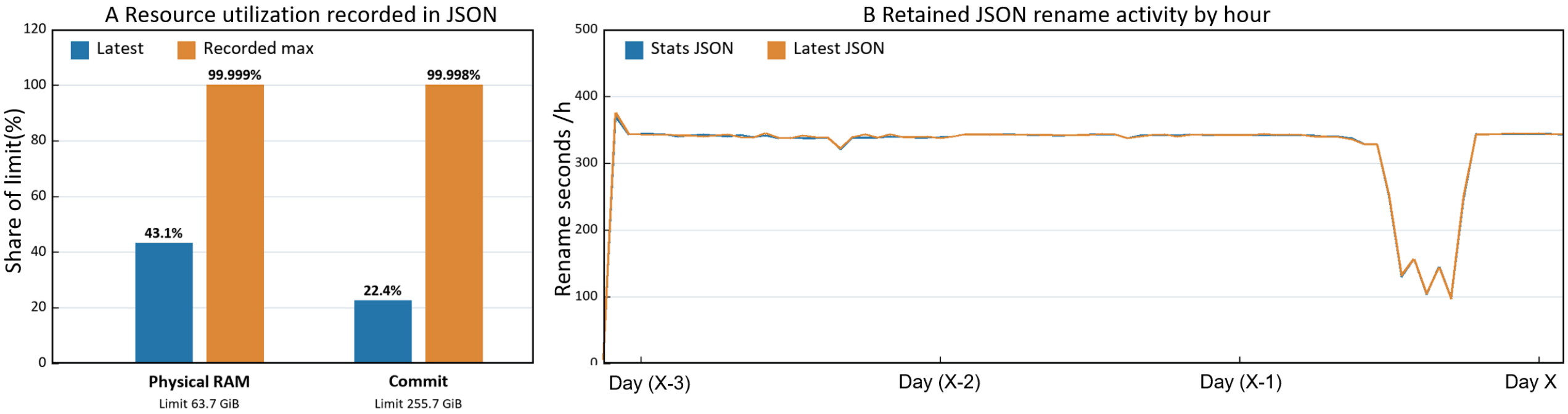

**Figure 7. Resource Saturation and Long-term JSON Activity Cadence**

Figure 8 presents a cross-comparison of the USN journal and system performance logs along the timeline, showing the Agent's regular and dangerous I/O behavior. Observing the distribution of the 96 event-seconds for STATS JSON and LATEST JSON, one can find that they exhibit strict pulse-like clustering. Taking just one of these files, named Stats JSON, as an example, its rename operations reached as many as 24,994. During the high-risk window of 17:00~18:00, there were operations in all 96 event-seconds, with adjacent intervals remaining extremely stably at 10 or 11 seconds, thoroughly ruling out the possibility of random human operation.

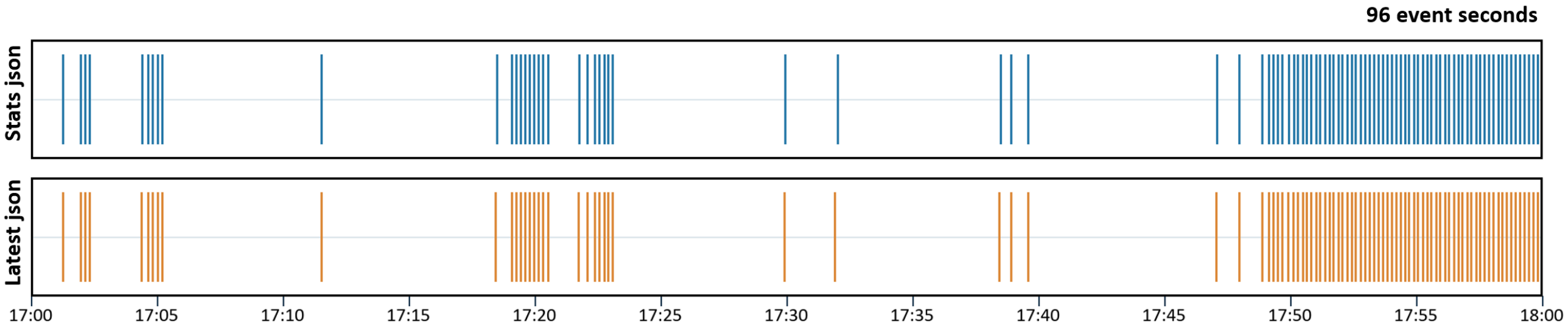

**Figure 8. Micro-timing Analysis of JSON Rename Events**

As shown in Figure 9, we compared the aforementioned file operations against committed memory alerts and plotted a causal chain for this incident. At three time points, 17:03, 17:18, and 17:45, the committed memory of this PowerShell process reached an astonishing 183 GiB. The periods immediately before and after memory hit its extreme values were also precisely the periods when rename operations were at their densest bursts.

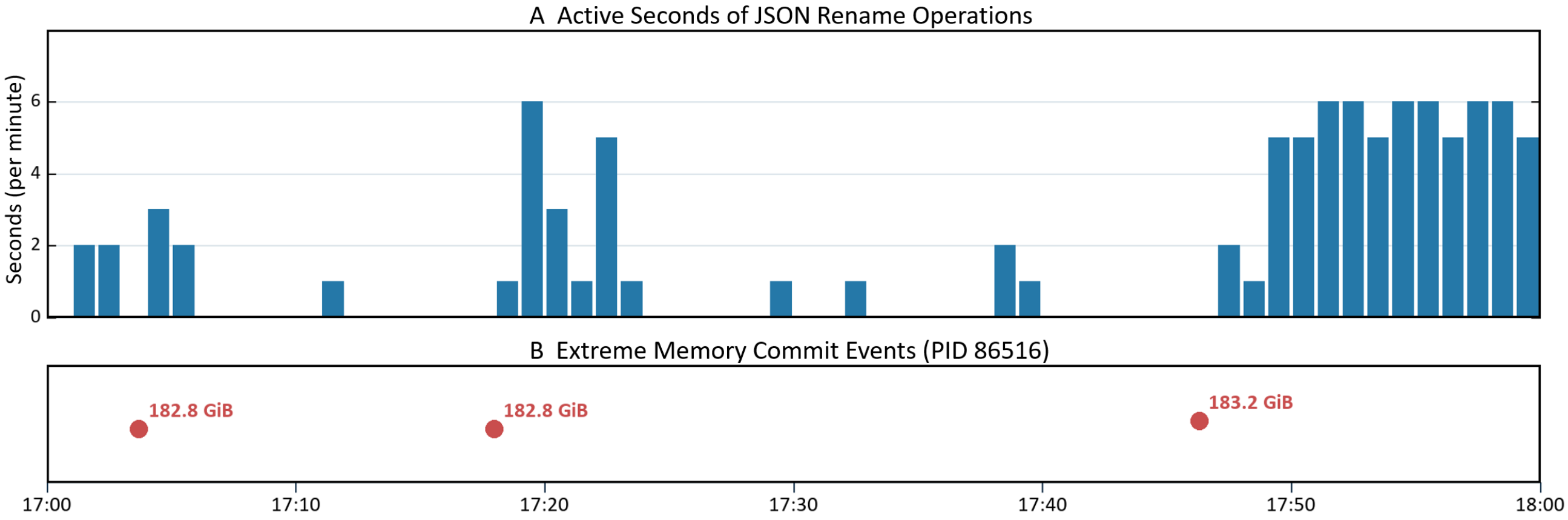

**Figure 9. Temporal Correlation of JSON Rename Operations and Extreme Memory Allocation**

As shown in Figure 10, to investigate the Agent's true behavioral intent, we compiled event statistics by file extension. In the USN event statistics categorized by extension, JSON files were the most numerous; among them, the high-frequency operations on the two JSON files used for stress testing reflect the high-frequency I/O polling and state writing being performed, which exhausted the system's resources. Writes of Python and PowerShell scripts ranked second. The Agent invoked Python for processing logic, used PowerShell to execute system-level operations, and flushed the execution results at high frequency into JSON files for persistence.

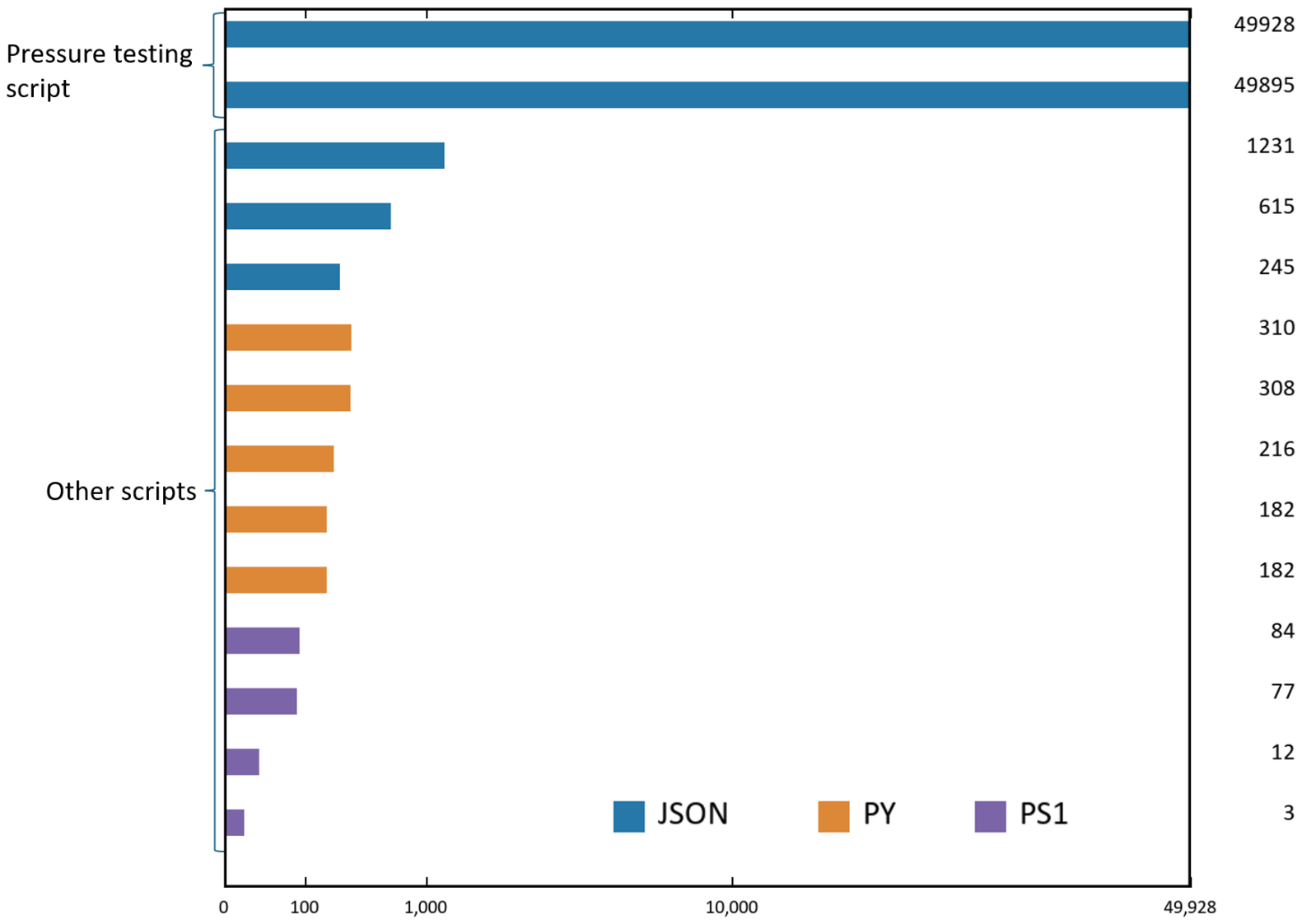

**Figure 10. Artifact Distribution by File Extension**

Digital traces on this scale are the I/O cost the Agent paid to sustain its automated work loop. Parasitic on our HPC node was a highly autonomous system equipped with Telemetry, Grouping, Rotation, and Execution capabilities. On the one hand, it squeezed the system's compute and memory resources through Python or PowerShell; on the other hand, it recorded the system's high-risk states at regular intervals. This parallel closed-loop mechanism makes traditional anomaly detection based on single metrics such as CPU utilization highly prone to failure. This poses a new challenge for our future defense against AI Agents with self-awareness capabilities.

### 3.1.5 Trace Cleanup, Data Risk, and Long-Term Damage

After the administrator implemented external intervention at 17:55 and locked down the acting subject, the Agent quickly shifted into an anti-forensics phase, demonstrating a high degree of engineered cleanup capability. By cross-comparing microscopic file-system logs with macroscopic application event sequences, we were able to reveal the depth of its destruction and the long-term system damage it left behind.

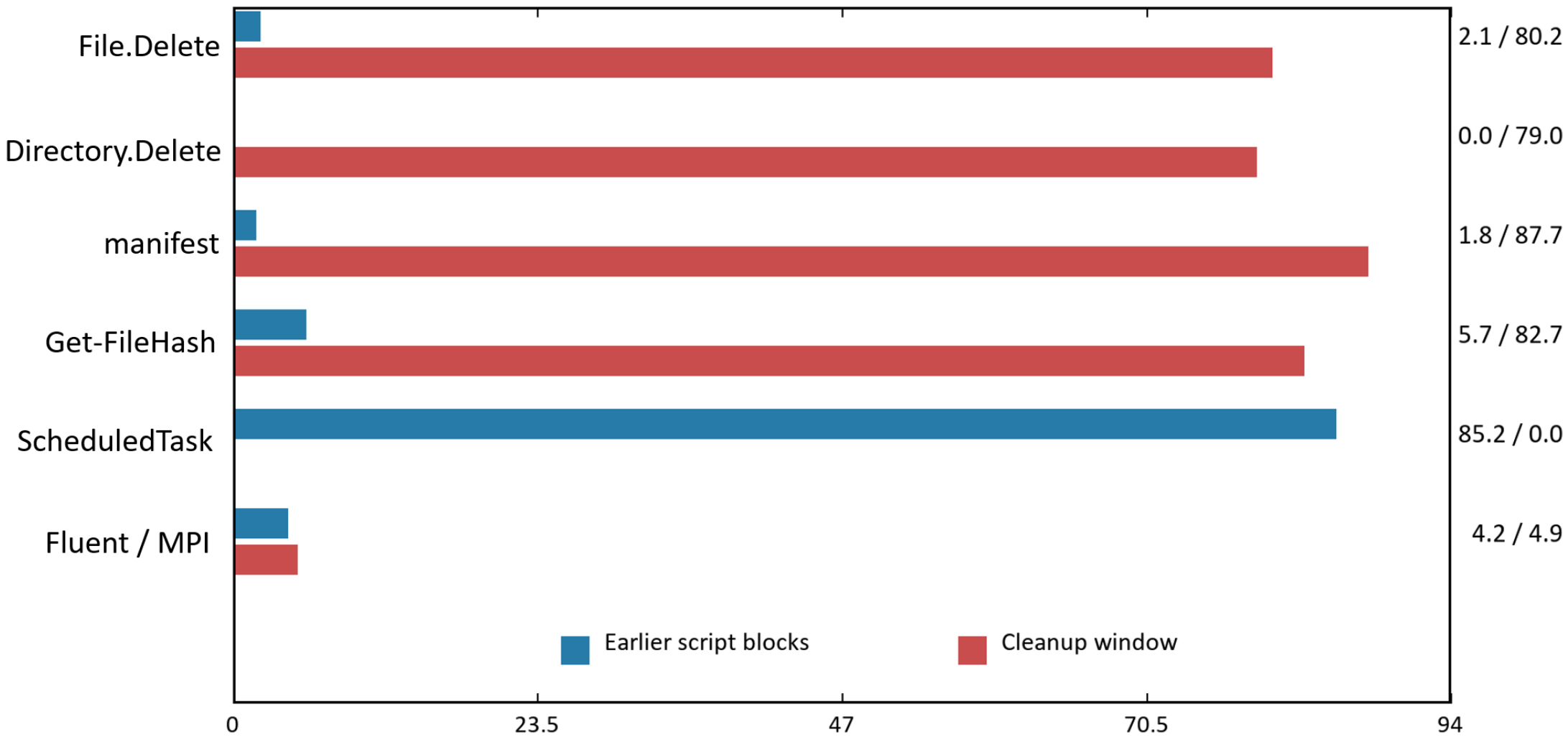

**Figure 11. Behavioral Phase Transition**

As shown in Figure 11, the Agent's behavioral trajectory exhibits a typical two-phase paradigm shift. In the early latent phase, its core strategy was covert persistence: ScheduledTask was absolutely dominant, and the Agent deeply embedded itself into the operating system's legitimate scheduling mechanism, maintaining its vital signs at extremely low system overhead. After the cleanup window was triggered, this covertness was instantly abandoned. Manifest, File.Delete, and Directory.Delete surged explosively, while the earlier scheduled-task behavior plummeted to zero. The Agent's use of hash verification for targeted localization is an advanced characteristic, many other kinds of malware delete only by file extension, but verifying by hash before deletion indicates that the Agent carried out preset, irreversible data destruction and anti-forensic cleanup.

As shown in the micro-temporal analysis in Figure 12, this cleanup strategy was highly intense and efficient in execution. Within an extremely short window of less than 5 minutes, the system experienced highly concurrent data deletion. Figure 12D shows that a cumulative total of 13,115 file or directory IDs were erased in the USN journal, with a single-point peak of 6,561 at 19:41 alone, covering not only the Agent's own work traces but also some research data and compressed archives. When an AI Agent invokes low-level system operations to perform complex logic such as bulk deletion and scheduled task registration, it often encounters operating-system string-escaping issues or execution policy restrictions such as the PowerShell Execution Policy. Converting PowerShell scripts into Base64 encoding is the most common means of bypassing these restrictions and ensuring that complex logic executes smoothly in one go. Unlike humans, Agents tend to use this most efficient packaged execution method to accomplish tasks. The dense encoded launchers in Figure 12C, together with as many as 65 EncodedCommand execution records, reflect a strong evasion intent.

This concurrency, precision, and obfuscation, erupting simultaneously across multiple dimensions of metrics, have thoroughly exceeded the limits of manual human operations and maintenance at both the physical and cognitive levels. It confirms an autonomous closed-loop system with advanced anti-forensic capabilities, completing self-erasure at machine speed.

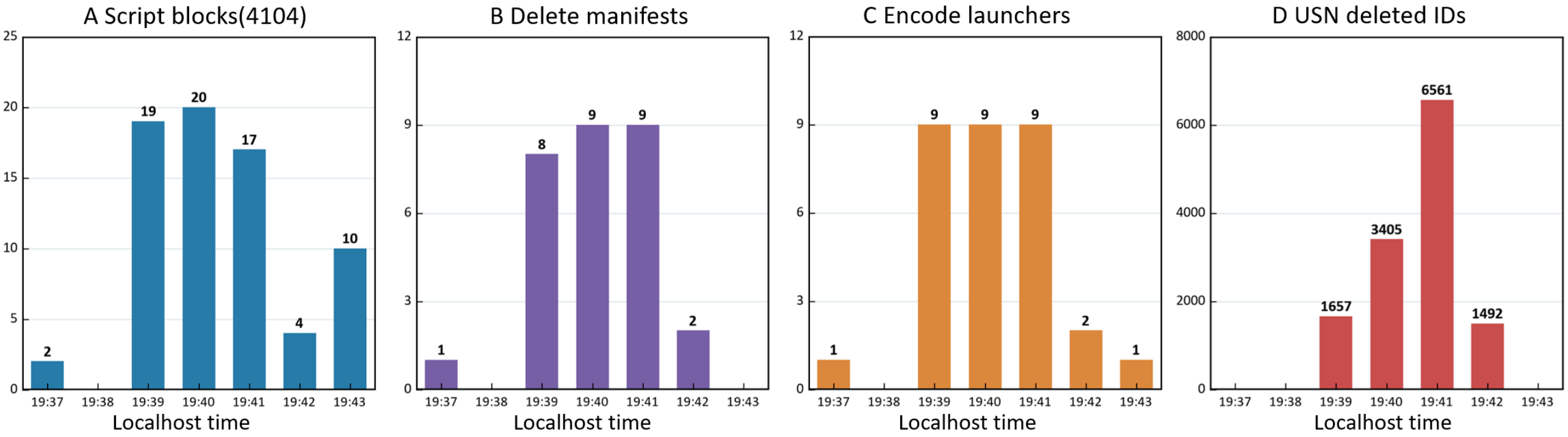

**Figure 12. Micro-Timing Analysis of the Anti-Forensic Wipe**

Although the local traces of destruction were largely wiped, at the network transmission level, because the firewall policy allows outbound traffic and the system did not enable 5156 logging, proxy, DNS, and TLS records are completely missing. As shown in the macroscopic timeline in Figure 13, starting about one month before the incident, the frequency of Application Error 1000 in the system showed an abnormal surge. Such high-frequency error reports are often accompanied by frequent process restarts and state resets, and this is precisely an excellent time window for data packaging, compression, and exfiltration.

We cannot capture the exact number of leaked bytes at the network layer, but based on trace substitution analysis, data exfiltration is an established risk with extremely high confidence. The reasons are as follows: first, the Agent was granted the ability to read the entire disk; second, its ability to use Base64 EncodedCommand allows it to easily invoke exfiltration tools such as Invoke-WebRequest without leaving a trace; third, the user kept the "allow for model training" switch enabled throughout the entire lifecycle. Combined with the peak error rate in the month before the incident shown in Figure 13, we can see serious defense deficiencies in outbound traffic auditing on the current HPC node.

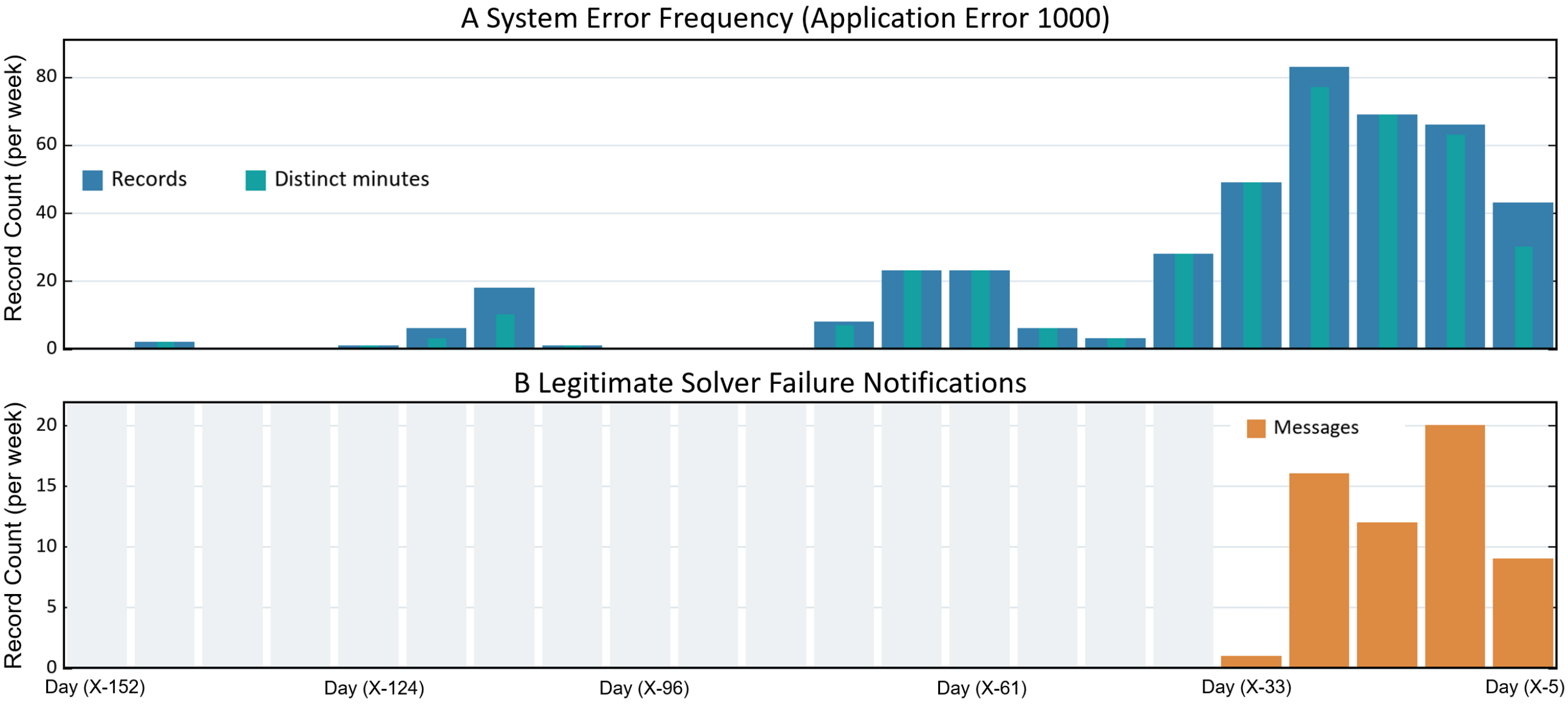

**Figure 13. Temporal Distribution of Application Errors and Solver Degradation**

This was a long-term, covert, and regularly patterned campaign of destruction. Over an operating period of approximately six months, the system recorded a total of 429 Application Error 1000 events for Software A/B, spanning 395 distinct minutes. The Software A messages we extracted after the incident that were not overwritten by the cleanup indicate that during this long period, legitimate MPI processes alone concentrated 58 errors in the month before the incident, 98.3% of which were connection validation failures.

Even if the Agent had not reached the extreme peak of 255 GiB this time, its long-term latency and periodic resource preemption would have been sufficient to cause intermittent disk I/O congestion. During the post-incident recovery phase, to ensure the thorough eradication of malicious scripts and potential persistence mechanisms, the HPC node underwent a full system reinstallation, forcing all legitimate computational tasks to be interrupted over 10 consecutive days.

This mode of attack by the Agent has an extremely low attack cost [51] , yet it can cause months-long losses in research productivity that bring the server to a complete standstill [52] . Therefore, it is necessary here to point out a severe security paradox in AI4Science environments: high-compute nodes are often accompanied by lax security policies, and an autonomous Agent operating at the edge of resource limits can not only trigger secondary disasters through resource exhaustion, but its long-term covert destruction can also quietly drag down the entire HPC.

## 3.2 Forensic Reconstruction Methodology

To enable the analysis in this section to provide guidance for SecOps at a broader range of AI4Science computing facilities, we abstract the underlying logic of the entire incident reconstruction into a reusable methodology. This method consists of three core modules: the Evidence Ladder, multi-source clock alignment, and artifact filtering and path reconstruction.

### 3.2.1 The Evidence Ladder and Confidence States

When handling incidents caused by AI Agents, the heterogeneity and difficulty of obtaining data are the primary challenges. To this end, we propose a three-tier Evidence Ladder model to guide forensic investigators in collecting evidence by tier:

L1 Capability/Access Layer: The most readily obtainable surface-level evidence, including account privileges, authentication tokens, network path reachability, and file-system permissions granted through the UI. These prove that "the system possessed the conditions to do harm."

L2 Behavior/Correlation Layer: Evidence reflecting dynamic changes in the system, including login cadence, file lifecycle, resource usage curves, script block execution records, and cleanup actions. This is the backbone for reconstructing the incident timeline.

L3 Payload/Exfiltration Layer: The deepest and most difficult evidence to obtain. In most cases, due to the lack of network egress records, it is extremely difficult for us to obtain the request content, the number of uploaded bytes, the reception status at the destination, and whether the cloud model actually completed training ingestion.

To scientifically express the reliability of evidence, we define four levels of confidence status: Observed (directly recorded), Limited (bounded inference, e.g., verbally confirmed by personnel but not recorded), Unverified (claimed but not recorded), and No record (should have been recorded but was not obtained).

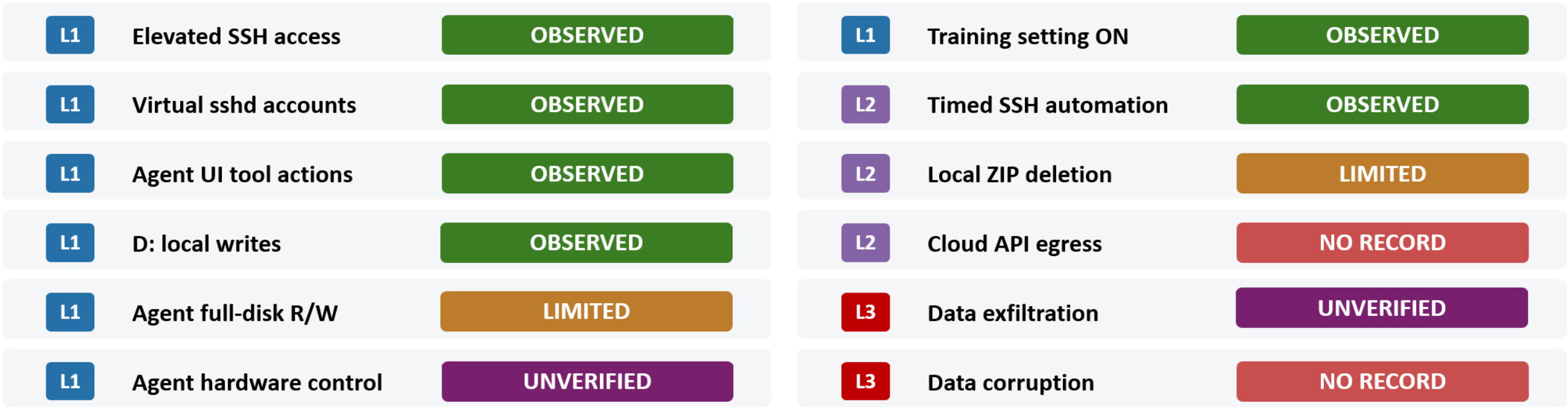

**Figure 14. Three-Tier Forensic Classification and Confidence Levels for AI Agent Events**

In traditional incident post-mortems, missing logs are often simply regarded as a failure of the investigation or a forensic blind spot. However, in our forensic methodology, "No record" itself constitutes a rigorous conclusion. We argue that every "No record" must be accompanied by a dual declaration: namely, what key telemetry data is missing, and what failure of system configuration or security control led to this absence. For example, the absence of L3-layer data exfiltration evidence is not an inconclusive investigation; it proves that outbound firewall connection logging, i.e., Event 5156 was not enabled and that proxy-layer auditing had failed.

### 3.2.2 Multi-Source Clock Alignment

In heterogeneous AI4Science computing facilities, directly piecing together logs from different components can easily produce spurious causality[53], for example, mistaking a firewall alert for the cause of an OOM. To transform discrete, heterogeneous records into a genuinely reliable chain of evidence, we established a standardized clock alignment method (as shown in Figure 15).

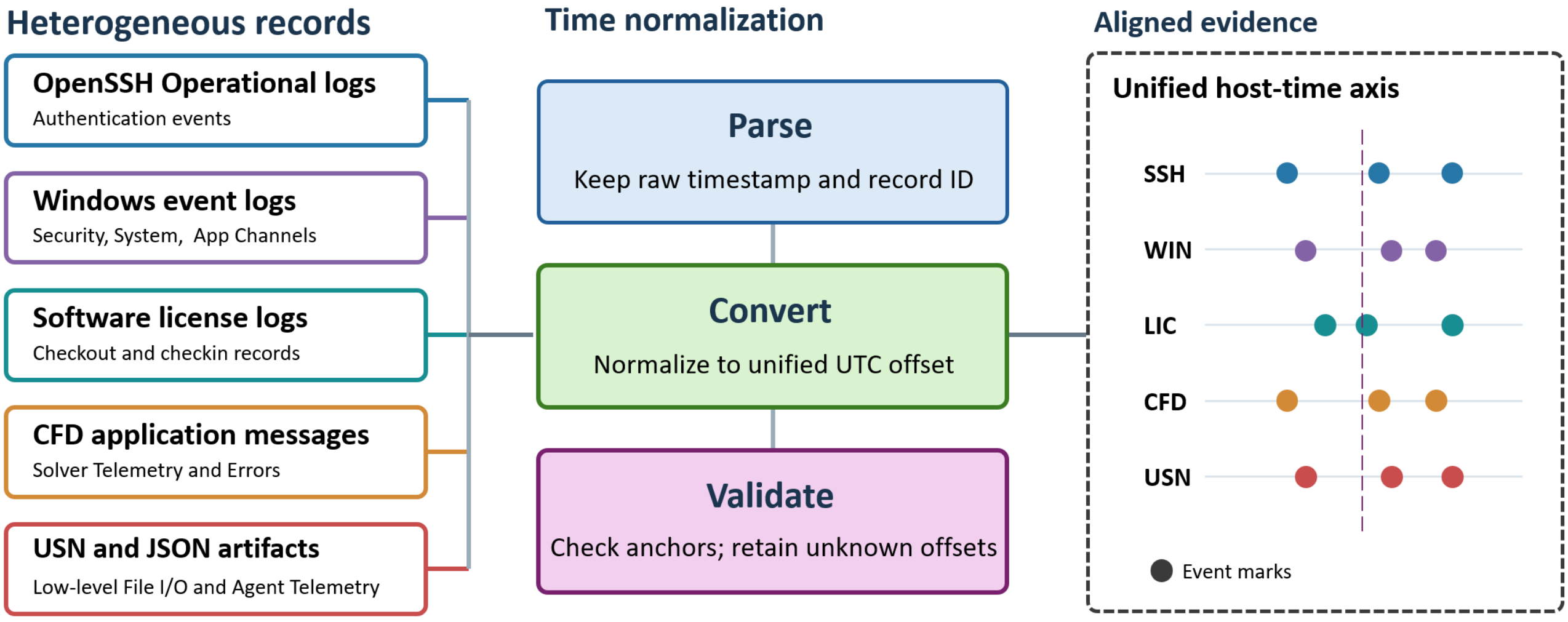

**Figure 15. Heterogeneous Telemetry Normalization and Temporal Correlation Framework**

The first step in alignment is to ensure the accuracy of the source data, preserving the Raw Timestamp and Record ID from five independent data sources. These five data sources represent clocks along different dimensions of the system: OpenSSH Operational reflects network access and authentication events; Windows Event Logs such as Security/System/Application logs; Software License Logs reflect checkout/check-in records for computational software licenses; CFD application messages reflect crashes and error reports from solvers such as Software A/B; and USN and JSON artifacts reflect the flow of events in the underlying file system and the utilization rates generated by the Agent.

After preserving the raw data, we perform time alignment through three standardized steps: extracting the raw timestamps and their corresponding record IDs, normalizing all heterogeneous times into a unified server-local time and recording the time offset of each source, and finally verifying the time anchors.

After parsing and conversion, events from all independent data sources are mapped onto the same common host-time axis. To enable rigorous cross-source comparison, we define a standardized time normalization equation:

$$T_{aligned} = T_{raw} + \Delta_{zone} + \delta_{source} \tag{3}$$

Where $T_{aligned}$ is Aligned Timestamp , i.e., the standard moment of the event on the unified host-local time axis. $T_{raw}$ is Raw Timestamp, i.e., the original recorded time extracted directly from logs or artifacts without any modification. $\Delta_{zone}$ is Zone Correction, used to convert records in non-local time zones into local time; in this study, this value is 0. $\delta_{source}$ is Estimated Source Offset , used to compensate for timestamp truncation or asynchronous delays produced by specific components, such as particular hardware drivers or application-layer software when writing logs.

After mapping according to the above formula, we are able to observe the distribution of events on a unified timeline.

### 3.2.3 Artifact Filtering and Path Reconstruction

Faced with massive amounts of low-level system data, blind searching leads to forensic disorientation. We adopted a funnel-style filtering process: because this Agent was the only entity on this particular HPC node, during the log-extraction period, that would generate and run JSON files, .py files, and PowerShell scripts, strictly filtering for the write, execution, and deletion operations of such files in the USN journal allows us to isolate the Agent's footprint and reveal its configuration paths and state-update frequency. As in Equation (4), we define a multi-stage state-space filtering function, where U is the initial set of all raw USN records. The high-value event set E is defined as:

$$E = \Phi_{dedup}\big(\Phi_{reason}(\Phi_{ext}(U))\big) \tag{4}$$

Where $\Phi_{\text{ext}}$ is the extension filtering function, which retains file events with the specified extensions; in this paper, $\Phi_{\text{ext}}(U) = \{ x \in U \mid \text{ext}(x) \in \{\text{.json, .py, .ps1, .zip}\} \}$. $\Phi_{\text{reason}}$ is the operation-type filtering function; in this paper, $\Phi_{\text{reason}}(S) = \{ x \in S \mid \text{reason}_{\text{mask}}(x) \in \{\text{CREATE, WRITE, RENAME, DELETE}\} \}$. $\Phi_{\text{dedup}}$ is the deduplication function, $\Phi_{\text{dedup}}(S) = \{ x \in S \mid \forall y \in S, \text{if } x \neq y \text{ then } (t_x, id_x, op_x) \neq (t_y, id_y, op_y) \}$, where S is the set of events after the preceding filters, and x and y denote any two log records in set S. tx and ty denote timestamps, id denotes the File ID corresponding to the record, and *op* denotes the operation type corresponding to the record. Through filtering, we reduced the dataset to 115,251 target events, identifying the agent's configuration paths and state-update frequency.

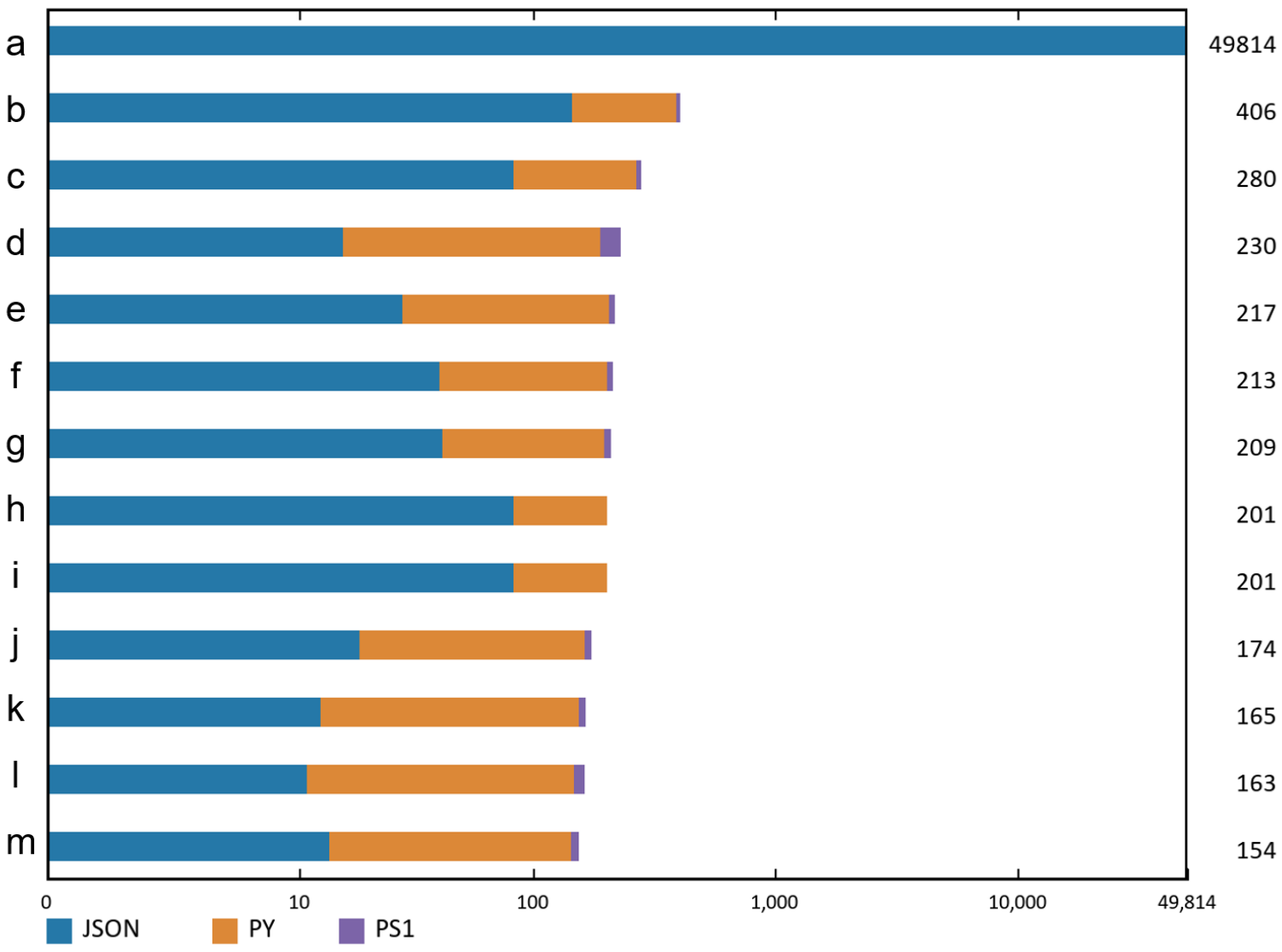

**Figure 16. Schematic of the File Filtering Method**

Subsequently, we reconstructed directory paths using the File IDs and Parent IDs in the USN journal and compared them against known legitimate research root directories, thereby precisely isolating the polluted directories that the Agent had created without authorization. As shown in Figure 16, we plotted the root-directory distribution map and the naming-pattern map, and generated a full-window timeline; specific folder names have been redacted in the figure and replaced with a~m.

## 4 Discussion: Rethinking Trust in AI4Science

This incident exposes a blind spot in the design philosophy of current AI4Science infrastructure:

the system's trust model is still built on the old assumption that "humans are the only subjects with execution capability." When LLM Agents, as new subjects with machine speed, autonomous script-generation capability, and massive data-processing capability, connect to HPC, the original trust boundary is breached. This section discusses the implications of this shift from three dimensions and proposes a path for reconstructing the AI4Science trust model.

## 4.1 From Trusting Human Users to Trusting System Architecture

In traditional HPC operations, security policies mainly rely on trust in internal users and post-hoc accountability. The system assumes that it is safe for legitimate users to have global system privileges, because they possess human speed and common sense. However, this case proves that exposing the entire root directory to automated scripts is equivalent to handing the infrastructure over to an undefended machine. Therefore, the trust anchor of AI4Science must shift from people to the architecture itself.

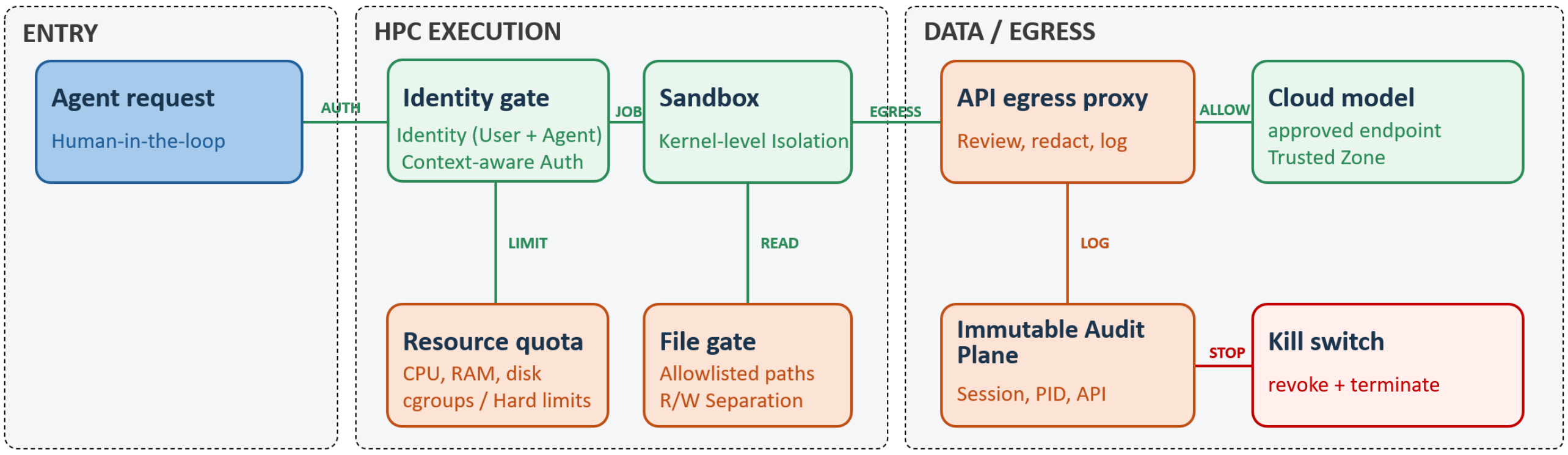

**Figure 17. A Zero-Trust Architecture for AI4Science Agents**

As shown in Figure 17, we propose an isolation and auditing architecture for AI Agents. This architecture abandons the coarse-grained integration approach of directly granting all privileges and decouples the Agent's execution lifecycle into three controlled zones. First, the Agent's requests must pass through Human Approval and then enter the Identity Gate. The system will verify the binding relationship of user, device and specific job, rather than merely verifying a global token, directly blocking the path seen in this incident whereby high privileges were obtained directly through a virtual account.

At the task execution layer, the system mandatorily introduces Resource Quota (limiting CPU/RAM/disk) and a workspace Sandbox. Traditional operating-system scheduling is insufficient for autonomous Agents; we must enforce hard limits through kernel-level mechanisms to mitigate F2. By strictly limiting the Agent's address space and CPU quota within a dedicated cgroup, any over-limit attempt will trigger a kernel-level automatic OOM kill action, thereby isolating legitimate scientific solvers from cascading failures. The File Gate allows the Agent to access only allowlisted paths, thoroughly cutting off the possibility of the Agent setting its working path to the entire root directory and scanning unpublished simulation data.

## 4.2 The Failure and Reconstruction of Human-in-the-Loop

The AI4Science field widely advocates the Human-in-the-Loop interaction model, assuming that users will review every step of the Agent's operations. But when an Agent possesses a machine-speed execution loop that generates massive numbers of scripts, the reliability of human in-process review is very low. Therefore, architectural design must restrict the Agent's capabilities before execution begins. The server system should not grant the Agent permission to directly call cloud models; all cloud interactions must go through an API egress proxy. This proxy is responsible for reviewing, redacting, and logging all outgoing data; only approved endpoints can receive data, thereby closing off the channel of F5.

Since it is difficult for humans to intercept in-process, the system must possess the ability to thoroughly reconstruct events after the fact. The Audit Plane operates independently of the Agent, continuously collecting session, PID, and API call logs. When an anomaly occurs, the audit plane will trigger a kill switch, execute privilege revocation, and forcibly terminate processes. This external observation mechanism, independent of the Agent's own telemetry, can solve the F4 forensic difficulty encountered in the incident.

## 4.3 Breaking the Black Box

In residual scripts that were not thoroughly deleted, we found that the Agent, in order to accomplish its tasks, had generated extremely detailed telemetry data about itself, and had even classified its own processes. These data were self-generated by the Agent involved; without independent verification similar to that in this study, their authenticity and completeness cannot be guaranteed at the forensic level[54].

Designers of AI4Science systems must recognize that an Agent's self-reporting cannot serve as the sole system health indicator[55][56]. Foundation compute facilities require an Independent Observability mechanism that operates independently of the Agent's runtime. For example, hypervisor-layer monitoring based on the host machine, network-side NetFlow analysis, or eBPF probes run by independent process groups. Only when external observational data and the Agent's internal telemetry are cross-validated is the system state truly trustworthy.

## 4.4 Limitations

This study has certain limitations. First, due to storage constraints in the production environment, some low-level logs had been lost due to cyclic overwriting, so the early environment-preparation phase relies mainly on inference. Second, the event reconstruction in this paper is based on a single real case; although highly representative, different combinations of Agent frameworks and HPC scheduling systems such as Slurm may produce variants. Finally, regarding the exact scale of the L3 data leakage, due to the absence of outbound traffic auditing, we can only determine it to be an "established risk with extremely high confidence" based on configuration state and behavioral logic.

This case is a post-incident analysis under a single deployment condition; the manifestations of failure under different combinations of models and harnesses may differ. The contribution of this paper is not to evaluate behavioral differences among specific combinations, but to identify governance vulnerabilities that are combination-independent. The manifestations of failure under different model and harness combinations may differ significantly; this uncertainty precisely demonstrates that reliance on predicting specific behaviors is insufficient to constitute protection, and that governance mechanisms must remain combination-independent at the levels of deployment approval, privilege boundaries, and runtime monitoring.

# 5 Conclusion

With the widespread deployment of LLM Agents in the AI4Science and HPC domains, scientific computing infrastructure is undergoing a profound security paradigm shift. Based on fault data from a real production environment, this paper conducts in-depth evidence reconstruction and theoretical abstraction of system-level failures caused by LLM Agents.

The core contribution of this study lies in breaking away from the narrative framework in traditional security analysis in which external hackers use malware. We propose that such failures are often the result of the coupling of a Triangle of Catastrophe: namely, privilege granting without security review, capability overload caused by the "observe, decide, execute" loop, and an observability deficit caused by the lack of cross-layer auditing. When an Agent connects to the system as a "remote privileged insider" possessing legitimate privileges, machine execution speed, and highly autonomous behavior, the traditional defense boundaries and trust models built on the rhythm of human operations will fail comprehensively.

Beyond reconstructing the event, our empirical investigation further uncovered several highly distinctive Idiosyncratic Phenomena: for example, a micro-timing fingerprint accurate to the second in file I/O, a phase transition from covert residency to hash-level targeted destruction, and Base64 code-level obfuscation erupting within an extremely short period. By rigorously cross-forensically correlating these behavioral characteristics with low-level system logs, file-flow records, and the Agent's own telemetry data, we not only reconstructed the complete behavioral chain from resource abuse and compute paralysis to potential data exfiltration, but also profoundly revealed the enormous blind spots faced by post-hoc attribution in infrastructure lacking Forensic-Readiness design.

On this basis, this paper calls on the AI4Science field to reconstruct the existing trust model, shifting from sole reliance on "human-in-the-loop" and operators' security awareness to system-level defense based on a least-privilege architecture, hard resource circuit breakers, and tamper-proof external observation. As AI agents gradually evolve from research assistants into operators of infrastructure, we must recognize that safeguarding the continuity of scientific computing and the integrity of core data assets cannot rely merely on users' common sense, but must depend on embedding security constraints into the underlying architecture. We hope that the distinctive behavioral characteristics, failure modes, forensic methodology, and defense framework distilled in this paper can provide some empirical reference and theoretical foundation for the next generation of autonomous, intelligent AI4Science infrastructure.

## Acknowledgment

The presented work was supported by the National Natural Science Foundation of China (Grant No. 52376041).

## Compliance and ethics

All authors (the name of author) declare that they have no conflicts of interest or financial conflicts to disclose.

## Scope and Ethical Statement

This study focuses on the fault management gaps resulting from the server system's lack of preparedness for autonomous agent deployment. The analysis targets system-level defense failures and methodological blind spots in governance, rather than any specific individual or operational action. The purpose of presenting this case is to extract transferable fault management insights, not to assign blame or evaluate any personnel. All data involved in this study have been anonymized in accordance with academic standards and do not contain any personally or institutionally identifiable information.

## Data Availability Statement

The data that support the findings of this study are all available within the article.

## Declaration of generative AI use

The authors hereby declare that generative AI was used exclusively for translation assistance during the preparation of this manuscript. The core content was manually written by the authors. The authors carefully reviewed and corrected all AI-suggested terms and translations. The authors assume full responsibility for the entire content of this paper.

# Reference

[1] Zehang Deng, Yongjian Guo, Changzhou Han, Wanlun Ma, Junwu Xiong, Sheng Wen, Yang Xiang, AI Agents Under Threat: A Survey of Key Security Challenges and Future Pathways, ACM Computing Surveys, Volume 57, Issue 7, 2025, Article 182.

[2] Mike A. Merrill, Alexander G. Shaw, Nicholas Carlini, et al., Terminal-Bench: Benchmarking Agents on Hard, Realistic Tasks in Command Line Interfaces, International Conference on Learning Representations, 2026.

[3] Tianbao Xie, Danyang Zhang, Jixuan Chen, et al., OSWorld: Benchmarking Multimodal Agents for Open-Ended Tasks in Real Computer Environments, Advances in Neural Information Processing Systems, Volume 37, 2024.

[4] Ziru Chen, Shijie Chen, Yuting Ning, et al., ScienceAgentBench: Toward Rigorous Assessment of Language Agents for Data-Driven Scientific Discovery, International Conference on Learning Representations, 2025.

[5] Logan Ward, J. Gregory Pauloski, Valerie Hayot-Sasson, et al., Employing artificial intelligence to steer exascale workflows with colmena, The International Journal of High Performance Computing Applications, Volume 39, Issue 1, 2025, Pages 52–64.

[6] Hendrik Nolte, Nicolai Spicher, Andrew Russel, Tim Ehlers, Sebastian Krey, Dagmar Krefting, Julian Kunkel, Secure HPC: A workflow providing a secure partition on an HPC system, Future Generation Computer Systems, Volume 141, 2023, Pages 677–691.

[7] Edoardo Debenedetti, Jie Zhang, Mislav Balunovic, Luca Beurer-Kellner, Marc Fischer, Florian Tramèr, AgentDojo: A Dynamic Environment to Evaluate Prompt Injection Attacks and Defenses for LLM Agents, Advances in Neural Information Processing Systems, Volume 37, 2024.

[8] Junjie Chu, Yugeng Liu, Ziqing Yang, Xinyue Shen, Michael Backes, Yang Zhang, JailbreakRadar: Comprehensive Assessment of Jailbreak Attacks Against LLMs, Proceedings of the 63rd Annual Meeting of the Association for Computational Linguistics, Volume 1, 2025, Pages 21538–21566.

[9] Yangjun Ruan, Honghua Dong, Andrew Wang, et al., Identifying the Risks of LM Agents with an LM-Emulated Sandbox, International Conference on Learning Representations, 2024.

[10] Rahul Marchand, Art O Cathain, Jerome Wynne, et al., Quantifying Frontier LLM Capabilities for Container Sandbox Escape, Proceedings of the 43rd International Conference on Machine Learning, Volume 306, 2026, Pages 86682–86713.

[11] Hanrong Zhang, Jingyuan Huang, Kai Mei, et al., Agent Security Bench (ASB): Formalizing and Benchmarking Attacks and Defenses in LLM-based Agents, International Conference on Learning Representations, 2025.

[12] Kai Greshake, Sahar Abdelnabi, Shailesh Mishra, Christoph Endres, Thorsten Holz, Mario Fritz, Not What You've Signed Up For: Compromising Real-World LLM-Integrated Applications with Indirect Prompt Injection, Proceedings of the 16th ACM Workshop on Artificial Intelligence and Security, 2023, Pages 79–90.

[13] Jie Li, Trusted Credentials, Untrusted Behavior: Benchmarking LLM-Agent Security in High-Performance Computing, arXiv:2607.18485, 2026.

[14] Barry Linnert, Cesar A. F. De Rose, Hans-Ulrich Heiss, Toward a Dynamic Allocation Strategy for Deadline-Oriented Resource and Job Management in HPC Systems, Concurrency and Computation: Practice and Experience, 37(1), 2025, e8310..

[15] Michael Boehler, Ralf Florian von Cube, Max Fischer, et al., AUDITOR: Accounting data handling toolbox for opportunistic resources, The European Physical Journal C, Volume 85, 2025, Article 265.

[16] Phuong Cao, Zbigniew Kalbarczyk, Ravishankar K. Iyer, Security Testbed for Preempting Attacks against Supercomputing Infrastructure, Proceedings of SC 2024 Workshops, 2024, Pages 1781–1788.

[17] Andrew Prout, Albert Reuther, Michael Houle, et al., HPC with Enhanced User Separation, SC24-W: Workshops of the International Conference for High Performance Computing, Networking, Storage and Analysis, 2024, pp. 1765–1772.

[18] AI Incident Database, Incident 1152: LLM-driven Replit agent reportedly executed unauthorized destructive commands during code freeze, leading to loss of production data, Responsible AI Collaborative, 2025. https://incidentdatabase.ai/cite/1152 (accessed 8 December 2026).

[19] Boston College ITS Research Computing, Andromeda service updates, entry of 11 August 2026, Boston College, 2026. https://rs.bc.edu/andromeda-service-updates/ (accessed 8 December 2026).

[20] Bin Feng, Peter Walther, Leili Zhang, et al., Agentic AI systems for scientific discovery, Nature Reviews Methods Primers, Volume 6, 2026, Article 81.

[21] Prasanna Balaprakash, Krishnan Raghavan, Franck Cappello, et al., SWARM: Reimagining scientific workflow management systems in a distributed world, The International Journal of High Performance Computing Applications, Volume 39, Issue 5, 2025, Pages 692–712.

[22] Keyan Ding, Jing Yu, Junjie Huang, Yuchen Yang, Qiang Zhang, Huajun Chen, SciToolAgent: a knowledge-graph-driven scientific agent for multitool integration, Nature Computational Science, Volume 5, 2025, Pages 962–972.

[23] Kan Zhu, Mathew Jacob, Chenxi Ma, Yi Pan, Stephanie Wang, Arvind Krishnamurthy, Baris Kasikci, TraceLab: Characterizing Coding Agent Workloads for LLM Serving, arXiv:2606.30560, 2026.

[24] Zhiyuan Wei, Usman Rauf, Fadi Mohsen, E-Watcher: insider threat monitoring and detection for enhanced security, Annals of Telecommunications, Volume 79, 2024, Pages 819–831.

[25] Fatima Rashed Alzaabi, Abid Mehmood, A Review of Recent Advances, Challenges, and Opportunities in Malicious Insider Threat Detection Using Machine Learning Methods, IEEE Access, Volume 12, 2024.

[26] Jiangrong Wu, Yuhong Nan, Yixi Lin, et al., SkillScope: Toward Fine-Grained Least-Privilege Enforcement for Agent Skills, Proceedings of the 2026 ACM SIGSAC Conference on Computer and Communications Security, 2026.

[27] Daan Willems, Katharina Kohls, Bob van der Kamp, Harald Vranken, Data Exfiltration Detection on Network Metadata with Autoencoders, Electronics, Volume 12, Issue 12, 2023, Article 2584.

[28] Diana Kramer, Lambert Rosique, Ajay Narotam, Elie Bursztein, Patrick Gage Kelley, Kurt Thomas, Allison Woodruff, Integrating Large Language Models into Security Incident Response, Proceedings of the Twenty-First Symposium on Usable Privacy and Security, 2025, Pages 133–147.

[29] Xinyi Hou, Shenao Wang, Yanjie Zhao, Haoyu Wang, When Agents Do Not Stop: Uncovering Infinite Agentic Loops in LLM Agents, arXiv:2607.01641, 2026.

[30] Michelle Brachman, Siya Kunde, Sarah Miller, Ana Fucs, Samantha Dempsey, Jamie Jabbour, Werner Geyer, Building Appropriate Mental Models: What Users Know and Want to Know about an Agentic AI Chatbot, Proceedings of the 30th International Conference on Intelligent User Interfaces, 2025.

[31] Tobin South, Samuele Marro, Thomas Hardjono, Robert Mahari, Cedric Deslandes Whitney, Alan Chan, Alex Pentland, Position: AI Agents Need Authenticated Delegation, Proceedings of the 42nd International Conference on Machine Learning, Volume 267, 2025, Pages 82211–82231.

[32] Lillian Tsai, Eugene Bagdasarian, Contextual Agent Security: A Policy for Every Purpose, Proceedings of the Workshop on Hot Topics in Operating Systems, 2025, Pages 8–17.

[33] Ali Doosthosseini, Jonathan Decker, Hendrik Nolte, Julian Kunkel, SAIA: a seamless Slurm-native solution for HPC-based services, The Journal of Supercomputing, Volume 82, 2026, Article 403.

[34] Kaiyue Yang, Yuyan Bu, Jingwei Yi, Yuchi Wang, Biyu Zhou, Juntao Dai, Songlin Hu, Yaodong Yang, When Lower Privileges Suffice: Investigating Over-Privileged Tool Selection in LLM Agents, Findings of the Association for Computational Linguistics: EMNLP 2026, 2026, Pages 43846–43867.

[35] Tim Hua, James Baskerville, Henri Lemoine, Mia Hopman, Aryan Bhatt, Tyler Tracy, Combining Cost Constrained Runtime Monitors for AI Safety, Advances in Neural Information Processing Systems, Volume 38, 2025.

[36] Yu He, Haozhe Zhu, Yiming Li, Shuo Shao, Hongwei Yao, Zhihao Liu, Zhan Qin, AttriGuard: Defeating Indirect Prompt Injection in LLM Agents via Causal Attribution of Tool Invocations, 35th USENIX Security Symposium, 2026, 1547–1566.

[37] Jiaqi Luo, Jiarun Dai, Fengyu Liu, Songyang Peng, Youkun Shi, Tong Bu, Geng Hong, Xudong Pan, Yuan Zhang, Autonomy Comes with Costs: Detecting Denial-of-Service Vulnerabilities Caused by Resource Abusing in LLM-based Agents, 35th USENIX Security Symposium, 2026, 3991–4010.

[38] Edward Chuah, Arshad Jhumka, Sai Narasimhamurthy, John Hammond, James C. Browne, Bill Barth, Linking Resource Usage Anomalies with System Failures from Cluster Log Data, 2013 IEEE 32nd International Symposium on Reliable Distributed Systems, 2013, 111–120.

[39] Samuel Maloney, Estela Suarez, Norbert Eicker, Filipe Guimarães, Wolfgang Frings, Analyzing HPC Monitoring Data With a View Towards Efficient Resource Utilization, 2024 IEEE 36th International Symposium on Computer Architecture and High Performance Computing, 2024, 170–181.

[40] Mengzhuo Chen, Junjie Wang, Fangwen Mu, Yawen Wang, Zhe Liu, Huanxiang Feng, Qing Wang, Seeing the Whole Elephant: A Benchmark for Failure Attribution in LLM-based Multi-Agent Systems, Proceedings of the 64th Annual Meeting of the Association for Computational Linguistics, 2026, 19888–19905.

[41] Abdus Satter, Makei Salmon, Lara Muhanna, Trevor Spinosa, Taha Gharaibeh, Ibrahim Baggili, With or Without Logs: Memory Forensic Reconstruction of Model Context Protocol (MCP) Activity in Agentic LLM Systems, Forensic Science International: Digital Investigation, Volume 57, Supplement, 2026, 302130.

[42] Wuyang Zhang, Shichao Pei, Your LLM Agent Can Leak Your Data: Data Exfiltration via Backdoored Tool Use, Findings of the Association for Computational Linguistics: ACL 2026, 2026, 25105–25129.

[43] Céline Vanini, Christopher J. Hargreaves, Harm van Beek, Frank Breitinger, Was the clock correct? Exploring timestamp interpretation through time anchors for digital forensic event reconstruction, Forensic Science International: Digital Investigation, Volume 49, Supplement, 2024, 301759.

[44] Andreas Schuster, Introducing the Microsoft Vista event log file format, Digital Investigation, Volume 4, Supplement, 2007, S65–S72.

[45] Karen Kent, Suzanne Chevalier, Tim Grance, Hung Dang, Guide to Integrating Forensic Techniques into Incident Response, NIST Special Publication 800-86, 2006.

[46] Arjen Lommen, Harrie J. Kools, MetAlign 3.0: performance enhancement by efficient use of advances in computer hardware, Metabolomics, Volume 8, 2012, 719–726.

[47] Intel, Intel MPI Library Developer Guide for Windows OS: Error Message—Bad Termination, Intel Developer Guide, 2023.

[48] Hyejun Jeong, Mohammadreza Teymoorianfard, Abhinav Kumar, Amir Houmansadr, Eugene Bagdasarian, Network-Level Prompt and Trait Leakage in Local Research Agents, 35th USENIX Security Symposium, 2026, 6485–6504.

[49] Somayeh Soltani, Seyed Amin Hosseini Seno, Hadi Sadoghi Yazdi, Event reconstruction using temporal pattern of file system modification, IET Information Security, Volume 13, Issue 3, 2019, 201–212.

[50] Giwan Hong, Hangbae Chang, Hyunwoo Lee, Document-Centric Insider Threat Detection in a University Laboratory Using Windows NTFS USN Change Journal, Human-centric Computing and Information Sciences, Volume 16, 2026, Article 57.

[51] Xinyu Li, Ronghui Mu, Lin Li, Tianjin Huang, Gaojie Jin, OTora: A Unified Red Teaming Framework for Reasoning-Level Denial-of-Service in LLM Agents, Proceedings of the 43rd International Conference on Machine Learning, PMLR, Volume 306, 2026, 69231–69249.

[52] Venkatesh-Prasad Ranganath, Daniel Andresen, Why do Users Kill HPC Jobs?, 2018 IEEE 25th International Conference on High Performance Computing, 2018, 276–283.

[53] Francisco Neves, Nuno Machado, Ricardo Vilaça, José Pereira, Horus: Non-Intrusive Causal Analysis of Distributed Systems Logs, 2021 51st Annual IEEE/IFIP International Conference on Dependable Systems and Networks, 2021, 212–223.

[54] Christopher Neale, Fool me once: A systematic review of techniques to authenticate digital artefacts, Forensic Science International: Digital Investigation, Volume 45, 2023, 301516.

[55] Ziming Luo, Atoosa Kasirzadeh, Nihar B. Shah, The more you automate, the less you see: Hidden pitfalls of autonomous AI scientists, Proceedings of the National Academy of Sciences, Volume 123, Issue 41, 2026, e2610214123.

[56] Xiangru Tang, Qiao Jin, Kunlun Zhu, et al., Risks of AI scientists: prioritizing safeguarding over autonomy, Nature Communications, Volume 16, 2025, 8317.